\documentclass[11pt,letterpaper]{article}
\usepackage[T1]{fontenc}
\usepackage[utf8]{inputenc}
\usepackage[letterpaper,margin=1in,top=.96in,bottom=.96in,headheight=14pt]{geometry}
\usepackage{amsmath,amsthm}
\usepackage{newtxtext,newtxmath}
\usepackage{microtype,booktabs,array}
\usepackage{pgfplots}
\pgfplotsset{compat=1.17,skcplot/.style={
 width=.486\linewidth, height=5.55cm,axis lines=left,tick align=outside,
 axis line style={black!50},ymajorgrids=true,grid style={black!11},
 tick label style={font=\footnotesize},label style={font=\small},
 title style={font=\small\bfseries,text=navy},mark size=1.35pt,line width=.9pt,
 legend style={draw=none,fill=white,font=\footnotesize,cells={anchor=west}},
 legend image post style={scale=.84},
 yticklabel style={/pgf/number format/fixed,/pgf/number format/precision=2}
}}
\usepackage{fancyhdr}
\usepackage[font=small,labelfont=bf,labelsep=period]{caption}
\definecolor{navy}{HTML}{173552}
\definecolor{blue}{HTML}{225EA8}
\definecolor{teal}{HTML}{00766D}
\definecolor{rust}{HTML}{B04E1B}
\usepackage[colorlinks,linkcolor=navy,citecolor=teal,urlcolor=blue,bookmarksnumbered]{hyperref}
\hypersetup{pdftitle={A Statistical Framework for Systemic Knowledge Collapse in Human and AI Collectives},pdfauthor={Hung-Nghiep Tran}}
\newtheorem{theorem}{Theorem}
\newtheorem{proposition}[theorem]{Proposition}
\newcommand{\Prob}{\mathbb P}
\newcommand{\E}{\mathbb E}
\newcommand{\ind}{\mathbf{1}}
\newcommand{\TV}{\operatorname{TV}}
\newcommand{\Bin}{\operatorname{Bin}}
\newcommand{\arxiv}[1]{\href{https://arxiv.org/abs/#1}{arXiv:#1}}
\begin{document}
\thispagestyle{plain}
\begin{center}
{\LARGE\bfseries A Statistical Framework for Systemic Knowledge Collapse\\[3pt]
in Human and AI Collectives\par}
\vspace{9pt}
{\large Hung-Nghiep Tran$^{1,2,\ast}$\par}
\vspace{4pt}
{\small
$^{1}$University of Information Technology, Ho Chi Minh City, Vietnam\\
$^{2}$Vietnam National University, Ho Chi Minh City, Vietnam\\[2pt]
$^{\ast}$\hypersetup{urlcolor=black}\href{mailto:nghiepth@uit.edu.vn}{nghiepth@uit.edu.vn}\par}
\end{center}
\vspace{2pt}
\begin{abstract}
People and AI agents can keep supplying one another with a false answer long after its original source is withdrawn. We develop a statistical framework for studying when such errors lead to systemic knowledge collapse, defined as uninterrupted majority endorsement of specified false claims across a prescribed share of previously mastered topics.

Two collectives can have identical individual correctness records at every round yet face substantially different risks. In a five-topic model, moving the same errors between communities shifts the large-population risk of collapse on at least three topics from 42.18\% to 57.82\%. These risks hold for every fixed horizon of at least five rounds, although every finite population in this model eventually recovers with probability one. We derive the minimum observation budget for distinguishing two equally likely placement laws better than chance while choosing one topic to rescue as effectively as a fully informed observer. In the limiting experiment, adaptive sampling leaves both separate costs unchanged yet cuts the joint cost from thirteen observations to ten. At ten observations the best such test is only 50.88\% accurate.

Correcting a source can also divert verification from other topics. With independent paths on three topics, a correction reduces expected initial errors yet raises the eight-round risk of persistent false majorities on at least two topics from 14.28\% to 65.24\%. Our results identify error placement and verification allocation as key determinants of collective reliability. The framework provides a statistical basis for evaluating and mitigating risks that individual accuracy measurements can leave undetected.
\end{abstract}

\section{Introduction}

People consult language models to learn unfamiliar subjects. AI agents use model outputs to write reports that other agents consult. Each reader can become a source. Suppose a tutoring system teaches a false rule. Some learners repeat the rule, others make unrelated mistakes, and still others answer correctly. The system is withdrawn. In the next round, learners consult one another. Has the error lost its source, or has it acquired many new ones?

A natural way to assess the damage is to measure how often each learner is wrong. Even a complete record of correct and incorrect responses leaves two questions open. Who makes the \emph{same} mistake? Whom do these learners consult? Two learners who agree on a false rule may find ample support for it in each other's reports. The same two reports in a group where most members know the truth may have little influence.

Language models can agree on answers to fictional questions \cite{zhou} and make the same mistake on benchmark items \cite{kimcorrelated}. Recent work studies fact recovery and the persistence of fabrications in agent networks \cite{yan,yu}. Peterson \cite{peterson} asks how reliance on AI can narrow the range of knowledge people draw on. We ask when specific false answers retain majority support \emph{simultaneously across many previously mastered topics}. We call this failure systemic knowledge collapse. It can occur even when the correct answers remain accessible.

Even detailed records can conceal systemic risk. We construct two populations with the same joint distribution of complete answer histories on \emph{every pair of topics}. Yet the probability that at least three of five topics sustain false majorities differs by over 15 percentage points in the large-population limit. Which observations, then, should an evaluator collect before deciding where to intervene?

Suppose collapse requires failure on at least three topics. Saving one failing topic while leaving the rest unchanged prevents collapse precisely when two others fail. An evaluator who can find a failing topic at this threshold can act as effectively as an oracle without knowing whether collapse will occur.

In practice, the people or agents who verify reports on one topic often have other topics to check. Consider a service that prioritizes disagreement. A source that is almost always wrong attracts few checks. Partially correcting it can bring the source closer to an even split and draw checks away from other topics. The same threshold that tells us where a rescue matters now tells us what the collective stands to lose.

\paragraph{Contributions.}
We study these decisions under a common measure of collective failure.
\begin{enumerate}
\setlength{\itemsep}{3pt}
\item \textbf{Systemic knowledge collapse.} We separate error composition, exposure and peer transmission. We define a loss that tracks the identity, persistence and breadth of false majorities and derive the value of interrupting one of them (\S\ref{sec:event}).
\item \textbf{Error placement.} We vary systemic risk at fixed individual correctness histories. We show why the limits in population size and time do not commute, which panels distinguish the placement laws and how a rescue can reverse their risk ranking (\S\S\ref{sec:placement} and~\ref{sec:observation}).
\item \textbf{Optimal evaluation and intervention.} We derive the minimum budget for a single audit that both distinguishes two placement laws with positive advantage under equal priors and attains the oracle's rescue risk. Adaptation can reduce the joint cost even when it saves nothing on either task alone (\S\ref{sec:budget}).
\item \textbf{Verification spillovers.} We show that correcting a source can increase systemic risk. For a threshold of two out of three topics, the increase exceeds 36.92 percentage points throughout a range of source error rates, at every horizon and under arbitrary dependence preserving the local path laws (\S\ref{sec:shared}).
\end{enumerate}

\section{A framework for systemic knowledge collapse}\label{sec:event}

\paragraph{From false premises to new sources.}
A false explanation may depend on several premises. Different messages can combine the same premises and reach overlapping audiences. Once the recipients begin to cite one another, the explanation can circulate without further contributions from its originator (Figure~\ref{fig:framework}).

\begin{figure}[!t]
\centering
\begin{tikzpicture}[x=1cm,y=-1cm,inner sep=0pt,font=\small,text=navy,
  heading/.style={font=\small\bfseries},
  key/.style={font=\footnotesize},
  little/.style={font=\footnotesize\bfseries},
  panel/.style={draw=navy!35,line width=.5pt},
  rule/.style={draw=navy!20,line width=.45pt},
  premise/.style={circle,minimum size=.66cm,line width=.8pt,draw=#1,text=#1,fill=#1!5},
  message/.style={rectangle,rounded corners=1.6pt,minimum width=.98cm,
    minimum height=.61cm,line width=.85pt,draw=#1,text=#1,fill=#1!6},
  reader/.style={circle,minimum size=.56cm,draw=navy!75,line width=.65pt,fill=white},
  link/quiet/.style={draw=navy!52,line width=.60pt},
  link/focus/.style={draw=focus,line width=.88pt},
  link/.style={->,>=stealth,link/#1,shorten >=.7pt,shorten <=.4pt,
    preaction={draw=white,line width=2.6pt,shorten >=5pt,shorten <=1pt}},
  peer/.style={line width=.85pt,draw=navy!60},
  report/.style={rounded corners=7pt,minimum width=1.52cm,minimum height=.65cm,
    line width=.78pt,draw=#1,fill=#1!6},
  on/.style={circle,minimum size=.29cm,fill=focus},
  off/.style={circle,minimum size=.27cm,draw=navy!65,fill=white,line width=.9pt}]
\definecolor{focus}{HTML}{B22D26}
\definecolor{correct}{HTML}{006550}
\colorlet{quiet}{navy!72}

\node[font=\normalsize\bfseries,anchor=west] at (0,.25) {One topic};
\draw[rule] (1.95,.25) -- (4.16,.25);
\node[anchor=west] at (4.42,.25) {\textcolor{focus}{$\mathbf{F}_1$}\enspace Focal false claim};
\node[anchor=west] at (9.02,.25) {\textcolor{blue}{$\mathbf{G}$}\enspace Other false answer};
\node[anchor=east] at (16.38,.25) {\textcolor{correct}{$\mathbf{T}$}\enspace Truth};

\foreach \left/\right in {0/5.05,5.05/10.10,10.88/16.38}{
  \fill[navy!5] (\left,.71) rectangle (\right,1.85);
  \draw[panel] (\left,.71) rectangle (\right,6.77);
  \draw[rule] (\left,1.85) -- (\right,1.85);
  \draw[rule] (\left,6.02) -- (\right,6.02);
}
\fill[white] (4.95,1.87) rectangle (5.15,6.00);
\node[heading] at (2.525,1.055) {A. Error--message graph};
\node[key] at (2.525,1.53) {Which errors occur together?};
\node[heading] at (7.575,1.055) {B. Message--reader graph};
\node[key] at (7.575,1.53) {Who sees each message?};
\node[heading] at (13.63,1.055) {C. Reader network};
\node[key] at (13.63,1.53) {Who can consult whom?};
\node[key] at (1.13,2.22) {False premises};
\node[key,fill=white,inner sep=2pt] at (5.05,2.22) {Messages};
\node[key] at (9.06,2.22) {Readers};
\node[key] at (13.63,2.22) {Reports at round 0};

\foreach \i/\y/\col in {1/2.96/focus,2/4.20/focus,3/5.44/quiet}
  \node[premise=\col] (a\i) at (1.13,\y) {$a_{\i}$};
\foreach \i/\y/\col in {1/2.96/focus,2/4.20/focus,3/5.44/quiet}
  \node[message=\col] (c\i) at (5.05,\y) {$c_{\i}$};
\foreach \i/\y in {1/2.82,2/3.51,3/4.20,4/4.89,5/5.58}
  \node[reader] (i\i) at (9.06,\y) {$r_{\i}$};
\foreach \i/\j/\col in {1/1/focus,1/2/focus,2/1/focus,2/2/focus,3/2/quiet,3/3/quiet}
  \draw[link=\col] (a\i) -- (c\j);
\foreach \i/\j/\col in {1/1/focus,1/2/focus,2/2/focus,2/3/focus,3/4/quiet}
  \draw[link=\col] (c\i) -- (i\j);
\node[key] at (2.525,6.39) {Both $c_1$ and $c_2$ contain $a_1$ and $a_2$.};
\node[key] at (7.575,6.39) {$r_1,r_2,r_3$ each see both premises.};

\draw[navy!70,densely dashed,line width=.75pt] (10.49,.71) -- (10.49,6.77);
\node[rotate=90,little,fill=white,inner sep=4pt] at (10.49,3.74) {Source withdrawn};
\def\reports{1/12.23/2.96/focus/F_1,2/15.03/2.96/focus/F_1,3/12.23/4.20/focus/F_1,4/15.03/4.20/blue/G,5/13.63/5.44/correct/T}
\foreach \i/\x/\y/\col/\lab in \reports
  \coordinate (r\i) at (\x,\y);
\foreach \i/\j in {1/2,2/3,3/1,2/4,3/4,4/5,3/5} \draw[peer] (r\i) -- (r\j);
\foreach \i/\x/\y/\col/\lab in \reports {
  \node[report=\col] at (r\i) {};
  \node at (\x-.36,\y) {$r_{\i}$};
  \draw[\col!45,line width=.52pt] (\x-.03,\y-.22) -- (\x-.03,\y+.22);
  \node[text=\col] at (\x+.32,\y) {$\lab$};
}
\node[key] at (13.63,6.39) {\textbf{3 of 5 readers} endorse $F_1$.};

\node[font=\normalsize\bfseries,anchor=west] at (0,7.39) {Across topics};
\draw[rule] (2.58,7.39) -- (5.21,7.39);
\node[on] at (5.63,7.39) {};
\node[anchor=west] at (6.01,7.39) {Strict majority for $F_j$};
\node[off] at (11.20,7.39) {};
\node[anchor=west] at (11.58,7.39) {No strict majority for $F_j$};

\fill[navy!5] (0,7.87) rectangle (16.38,8.65);
\node[heading,anchor=west] at (.30,8.26) {D. Systemic knowledge collapse};
\node[anchor=east] at (16.08,8.26) {Which false claims retain a majority in every round?};
\node[little,anchor=west] at (.30,9.00) {False claim};
\foreach \t in {0,...,4} \node[little] at (4.23+1.60*\t,9.00) {Round \t};
\node[little,anchor=west] at (11.69,9.00) {Persistent?};
\draw[rule] (0,9.34) -- (16.38,9.34);
\fill[focus!5] (.01,10.56) rectangle (16.37,11.16);
\foreach \i/\bits/\out in {1/{1,1,1,1,1}/1,2/{1,1,0,0,0}/0,3/{1,0,1,1,1}/0,4/{1,1,1,1,1}/1,5/{1,1,1,1,1}/1}{
  \pgfmathsetmacro{\rowy}{9.03+.61*\i}
  \node[anchor=west] at (.30,\rowy) {$F_{\i}$};
  \ifnum\i=1
    \node[key,anchor=west] (example) at (1.02,\rowy) {3 of 5 readers in C};
    \draw[->,>=stealth,draw=quiet,line width=.6pt,shorten <=4pt]
      (example.east) -- (3.97,\rowy);
  \fi
  \foreach \b [count=\k from 0,remember=\b as \prevbit (initially 0)] in \bits {
    \ifnum\b=1
      \ifnum\prevbit=1
        \draw[focus!55,line width=1.15pt] (4.23+1.60*\k-1.46,\rowy) -- (4.23+1.60*\k-.14,\rowy);
      \fi
      \node[on] at (4.23+1.60*\k,\rowy) {};
    \else
      \node[off] at (4.23+1.60*\k,\rowy) {};
    \fi}
  \ifnum\out=1
    \node[heading,anchor=west] at (11.69,\rowy) {Yes};
  \else
    \node[anchor=west] at (11.69,\rowy) {No};
  \fi
}
\foreach \y in {10.25,10.86}
  \draw[navy!35,line width=.45pt] (12.32,\y-.155) -- (12.32,\y+.155);
\node[key,anchor=west] at (12.51,10.25) {Lost in round 2};
\node[key,anchor=west] at (12.51,10.86) {Lost at 1, regained at 2};
\draw[rule] (0,12.39) -- (16.38,12.39);
\fill[navy!4] (.01,13.04) rectangle (11.39,13.70);
\draw[rule] (11.40,8.65) -- (11.40,13.70);
\node[key,anchor=west] at (.30,12.72) {Current majorities};
\node[little,anchor=west] at (.30,13.37) {Uninterrupted majorities};
\foreach \t/\nowcount/\allcount in {0/5/5,1/4/4,2/4/3,3/4/3,4/4/3}{
  \node at (4.23+1.60*\t,12.72) {\nowcount};
  \node[heading] at (4.23+1.60*\t,13.37) {\allcount};
}
\node[font=\normalsize\bfseries,text=focus] at (13.89,12.76) {3 of 5 topics};
\node[key] at (13.89,13.32) {60\% threshold met};
\draw[panel] (0,7.87) rectangle (16.38,13.70);
\end{tikzpicture}
\caption{How a false claim can outlive its source. The highlighted paths in A and B trace the two premises of $F_1$ through two messages to three readers. Exposure alone does not imply endorsement. In C, the three readers endorse $F_1$ at withdrawal. This determines only the first dot of the first row in D. The other observations illustrate the definition without assuming a transmission rule. Only $F_1$, $F_4$ and $F_5$ retain a majority throughout. With equal topic weights, this meets the $60\%$ threshold for systemic collapse.}
\label{fig:framework}
\end{figure}

Following the skill--text perspective of Arora and Goyal \cite{arora}, we describe exposure by two bipartite graphs that share the same messages. Their incidence matrices record two kinds of links. In Figure~\ref{fig:framework}A, $E_{ac}=1$ exactly when message $c$ contains error component $a$. In B, $L_{ci}=1$ exactly when reader $r_i$ sees message $c$. For a false claim $F_j$ requiring a set $A_j$ of premises, the indicator
\[
B_{ij}=\ind\bigg\{\exists c: L_{ci}=1,\quad \prod_{a\in A_j} E_{ac}=1\bigg\}
\]
records whether a reader sees all required premises in a single message. For $A_1=\{a_1,a_2\}$, reader $r_2$ sees both messages containing the pair. Counting readers once gives $(B_{11},\ldots,B_{51})=(1,1,1,0,0)$.

Allowing readers to combine premises across messages reverses the order of the quantifiers. For every $a\in A_j$, there must be some message $c$ with $L_{ci}E_{ac}=1$. Different messages may supply different premises. Neither exposure rule determines endorsement. A response law maps exposure, prior knowledge and shared randomness to reports at time zero. Subsequent reports depend on a peer graph, retained information, and any new evidence.

The dashed line in Figure~\ref{fig:framework} marks withdrawal of the source. Panel C shows the same readers and their peer links. We specify the distribution of reports at withdrawal, either by routing messages to readers (\S\ref{sec:placement}) or by allocating checks before publication (\S\ref{sec:shared}). Inferring that distribution from a volume of chats alone would require additional assumptions about exposure and adoption.

\paragraph{Identity, persistence and breadth.}
Fix a domain of $D$ questions with stable answers. Establish prior mastery by a baseline assessment. For each topic $j$, specify a false proposition $F_j$ and the eligible population of size $N_j$. At each scheduled publication $t$, let $f_j(t)$ be the fraction endorsing $F_j$. Count paraphrases by meaning and stance. A denial, a quotation and an abstention contribute zero to the numerator. All eligible participants remain in the denominator. Start at publication $0$, when the original source stops contributing. For horizon $H$, weights $w_j\ge0$ summing to one and $0<\alpha\le1$, define
\begin{equation}\label{eq:event}
Y_j=\ind\{f_j(t)>1/2\ \text{for every }0\le t\le H\},\qquad
C=\sum_{j=1}^D w_jY_j,\qquad R=\Prob(C\ge\alpha).
\end{equation}
Here $C$ measures the breadth of persistent false dominance and $R$ measures its probability over episodes. For equal weights write $S=\sum_j Y_j$ and $K=\lceil D\alpha\rceil$. The event becomes $S\ge K$. We use $H\ge1$ for persistence and $H=0$ as an entry control. All examples admit a common all-correct baseline before exposure.

The last two rows of Figure~\ref{fig:framework}D count false majorities in the current round and those uninterrupted since withdrawal. The counts first diverge in round 2, when $F_3$ regains its majority just as $F_2$ loses its own. Writing $I_{jt}=\ind\{f_j(t)>1/2\}$, we have
\[
 \underbrace{\min_t\sum_j I_{jt}}_{\text{Fewest majorities in any round}}=4,\qquad
 S=\underbrace{\sum_j\min_t I_{jt}}_{\text{Uninterrupted majorities}}=3.
\]
With equal weights, $C=3/5$. This episode meets the threshold $\alpha=.6$ but would fall short at $\alpha=.8$.

A tie ends dominance. It may leave truth in the minority. A succession of different wrong majorities can sustain a high error rate while failing the identity requirement in \eqref{eq:event}. A population can converge to the correct answer with little diversity. Conversely, the truth can remain available in an archive while a false answer dominates public reports. We use \emph{knowledge collapse} for this observable failure of collective reporting. Claims about private belief, irrecoverability or the loss of rare knowledge require other outcomes. A domain and a sampling frame are essential to any claim about scale.

\paragraph{What to observe.}
Let $d$ be a transcript collected before intervention. For two possible placement laws with equal prior, the best probability of classifying the law is $(1+\TV(P_A^d,P_B^d))/2$, where the measures are the distributions of the transcript. Predicting the current episode has conditional error $\min(p_d,1-p_d)$ with $p_d=\Prob(C\ge\alpha\mid d)$. The law may be unknown even when a particular outcome is predictable.

\paragraph{Where to intervene.}
Suppose an independent resource guarantees that one chosen topic $j$ loses its false majority at least once by the deadline. It leaves the other paths unchanged. We call this action a \emph{rescue}. In the coupled untreated episode the reduction in conditional risk is
\begin{equation}\label{eq:pivotal}
\Delta_j(d)=\Prob(Y_j=1,\ \alpha\le C<\alpha+w_j\mid d).
\end{equation}
Indeed the new breadth is $C-w_jY_j$. Only a crossing of the threshold changes the loss. With equal weights and a choice $J=J(d)$ the residual risk is
\begin{equation}\label{eq:oracle}
R_J=\Prob(S>K)+\Prob(S=K,\ Y_J=0).
\end{equation}
The first term is unavoidable. A single rescue cannot bring $S>K$ below $K$. An oracle that knows all the $Y_j$ eliminates the second term by selecting a persistent topic whenever $S=K$. An evaluator can match this risk without ever determining whether $S=K$.

If each rescue succeeds with probability $\rho>0$ independently of the paths and transcript, and failure leaves all paths unchanged, the gains in \eqref{eq:pivotal} scale by $\rho$ with the same ranking. When a rescue diverts resources from other topics, we must evaluate the joint paths after intervention.

\section{How error placement determines persistence}\label{sec:placement}

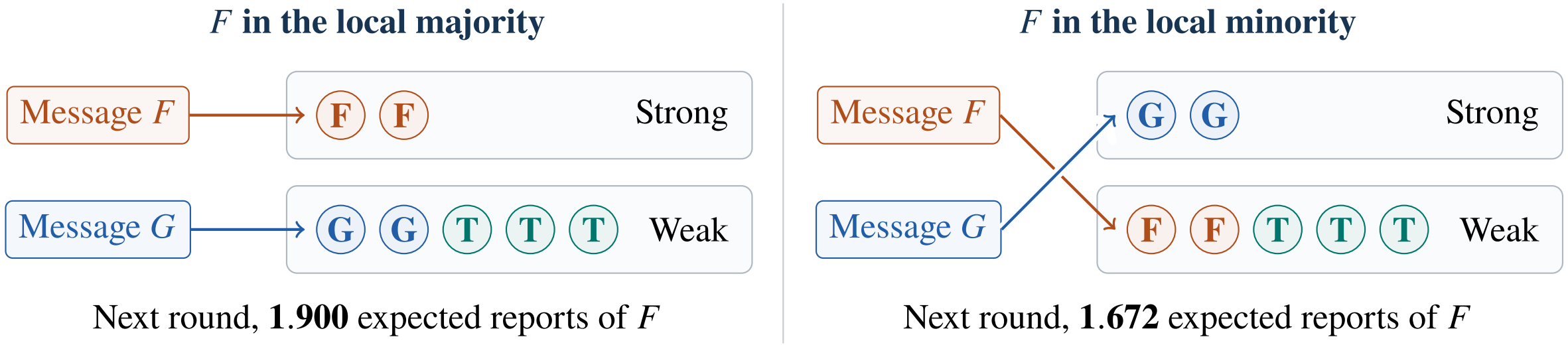
\begin{figure}[ht]
\centering
\begin{tikzpicture}[x=1cm,y=1cm,font=\small,
  msg/.style={rectangle,rounded corners=2pt,draw=#1,text=#1,fill=#1!5,
    minimum width=1.67cm,minimum height=.57cm,font=\small},
  person/.style={circle,draw=#1,fill=#1!8,text=#1,inner sep=0pt,
    font=\small\bfseries,minimum size=.48cm},
  group/.style={draw=navy!35,rounded corners=3pt,fill=navy!2}]
\foreach \offset/\toplabel/\bottomlabel/\topcolor/\bottomcolor/\expect in
 {0/F/G/rust/blue/1.900,8.08/G/F/blue/rust/1.672}{
 \begin{scope}[xshift=\offset cm]
 \node[font=\small\bfseries,text=navy] at (3.70,2.55)
   {\ifdim\offset pt=0pt $F$ in the local majority\else $F$ in the local minority\fi};
 \draw[group] (2.80,1.21) rectangle (7.44,2.08);
 \draw[group] (2.80,.07) rectangle (7.44,.94);
 \node[msg=rust] (f) at (.92,1.645) {Message $F$};
 \node[msg=blue] (g) at (.92,.505) {Message $G$};
 \ifdim\offset pt=0pt
   \draw[->,thick,rust] (f.east) -- (2.98,1.645);
   \draw[->,thick,blue] (g.east) -- (2.98,.505);
 \else
   \draw[->,thick,rust] (f.east) -- (2.98,.505);
   \draw[->,thick,blue,preaction={draw=white,line width=3pt}] (g.east) -- (2.98,1.645);
 \fi
 \foreach \x in {3.34,3.97}{
   \node[person=\topcolor] at (\x,1.645) {\toplabel};
   \node[person=\bottomcolor] at (\x,.505) {\bottomlabel};}
 \foreach \x in {4.60,5.23,5.86}{\node[person=teal] at (\x,.505) {T};}
 \node[anchor=east] at (7.34,1.645) {Strong};
 \node[anchor=east] at (7.34,.505) {Weak};
 \node at (3.70,-.40) {Next round, $\mathbf{\expect}$ expected reports of $F$};
 \end{scope}}
\draw[navy!25] (7.75,-.63) -- (7.75,2.76);
\end{tikzpicture}
\caption{Two routings of the same messages in one pair of communities ($n=1$). Each circle is a reader at withdrawal. Each message reaches just the two readers bearing its label. The other three retain the truth $T$. Under the peer rule below, each reader reports the local error ($F$ or $G$) in the next round with probability $.95$ in the upper group and $.3344$ in the lower group. The same two initial reports of $F$ thus give different expected counts one round later.}
\label{fig:placement}
\end{figure}

Suppose an evaluator records who is wrong and counts how often each wrong answer occurs. What information is still missing? We can permute the wrong answers among those readers. Figure~\ref{fig:placement} shows why this freedom matters.

\subsection{One topic with two false answers}

Let $T$ denote the true response and $F,G$ distinct false answers. Partition $64n$ readers into a core of $29n$ and five pairs of communities. Each pair contains a strong community with $2n$ readers, all wrong, and a weak community with $5n$ readers, of whom exactly $2n$ are wrong at fixed positions. Strength here refers to the initial local majority of the error. The core starts unanimously at $F$. For pair $i$, set $Z_i=1$ if the strong community's error is $F$ and the weak community's error is $G$. Swap these labels when $Z_i=0$.

\begin{table}[ht]
\centering
\caption{Reports at withdrawal in units of $n$ readers. Each pair contributes exactly two units of each false answer. Swapping the labels moves the focal error between a local majority and a local minority.}
\label{tab:blocks}
\begin{tabular}{@{}lrrrl@{}}
\toprule
Community & Size & Correct & Wrong & Identity of the error\\
\midrule
Core & 29 & 0 & 29 & $F$\\
Strong, pair $i$ & 2 & 0 & 2 & $F$ if $Z_i=1$, otherwise $G$\\
Weak, pair $i$ & 5 & 3 & 2 & $G$ if $Z_i=1$, otherwise $F$\\
\midrule
Core and all five pairs & 64 & 15 & 49 & $39$ units of $F$, $10$ of $G$\\
\bottomrule
\end{tabular}
\end{table}

The two incidence graphs in \S\ref{sec:event} can generate this state. Start with correct readers. Within each pair give one message containing the premises for $F$ and one containing the premises for $G$ to two disjoint audiences of $2n$ readers each. One audience is the strong community and the other is the designated subset of the weak community. A bit swaps the two audiences. Give the core a fixed message for $F$. Assume each exposed reader adopts the indicated conclusion and the unexposed readers retain truth. This realizes the placement by changing only routing, preserving every message's reach and every reader's exposure count. The adoption rule is a construction. The audit assumes the routing log is hidden.

In each subsequent synchronous round, each reader receives direct evidence of the truth with probability $.05$. Otherwise the reader samples three preceding reports uniformly with replacement from the same community, possibly including their own, and adopts the majority. Evidence flags and draws are independent of placement and across readers, rounds and topics. Only truth and one local error can occur in each community. This is node-biased three-sample majority with self-sampling and bias toward truth. Cruciani et al. \cite{cruciani} show that a majority can persist for superpolynomial time despite a weak opposing bias.

The sizes in Table~\ref{tab:blocks} turn local reinforcement into a simple threshold. A majority requires more than $32n$ reports of $F$. The core supplies at most $29n$. With three strong groups on its side, $F$ starts with $35n$ supporters in the core and strong groups alone. With two it has just $33n$ there. As the weak groups lose their errors, even a modest loss of support in the strong groups can decide the outcome.

\begin{proposition}[Matched accuracy and a local majority]\label{prop:local}
Every pair of placement laws admits a coupling with identical correctness indicators for all readers at all rounds. For fixed $5\le H<\infty$, as $n\to\infty$ the probability that $Y$ differs from $\ind\{|Z|\ge3\}$ tends to zero under every placement law.
\end{proposition}

\begin{proof}
Use the same evidence flags and peer indices. Encoding each report as true or locally wrong leaves identical initial states and update rules. Hence the binary records agree pathwise. Conditional on this single common schedule, a reader's complete labelled record depends on at most one placement bit.

Let $M(u)=3u^2-2u^3$, the probability that at least two of three independent votes with error probability $u$ are wrong. Conditional on the previous local error fraction $u$, the next wrong count in a community of size $N$ has distribution $\Bin(N,.95M(u))$. At every fixed number of rounds, conditional concentration and continuity give simultaneous convergence of all community fractions by induction. Write $a_t$ for the limiting error fraction in the core and strong communities, $b_t$ in the weak ones. Both iterate $u\mapsto .95M(u)$, starting at $1$ and $.4$. With $X=|Z|$ the limiting focal share satisfies
\begin{equation}\label{eq:share}
 64 f(t)=(29+2X)a_t+5(5-X)b_t.
\end{equation}
The classification tolerates deviations up to $.005$ per update from this map in each community as long as no other labels enter. Indeed $.95M(.93)-.005=.9316867$. The strong and core errors thus stay above $.93$ and are at most $.955$ after one step. Five iterations of $.95M(u)+.005$ from $.4$ give less than $.02$. For $X\ge3$ the core and strong groups alone contribute at least $35(.93)>32$ units of $F$ at every round. For $X\le2$, their contribution plus the weak groups' contribution at round five is at most $33(.955)+15(.02)<32$ units, maximizing the upper bound at $X=2$. These strict inequalities prove the claim.
\end{proof}

\paragraph{Persistence and eventual recovery.}
Fix a placement with $X\ge3$. Let $s_n(H)$ be the probability that $F$ retains its majority through round $H$. Each of the eleven communities has at least $2n$ readers. Conditional on the preceding reports, Hoeffding's inequality bounds the probability of a deviation exceeding $\delta=.005$ in one update by $2\exp(-4n\delta^2)$. By the preceding proof, a loss requires such a deviation in at least one of the $11H$ updates. A sufficient event for loss is that all $64n$ readers receive direct evidence in one round. This occurs independently with probability $20^{-64n}$ per round, and unanimous truth is absorbing. Thus for $1\le H<\infty$,
\[
 1-22H e^{-n/10000}\ \le\ s_n(H)\ \le\ (1-20^{-64n})^H.
\]
It follows that the two limits do not commute.
\[
 \lim_{H\to\infty}\lim_{n\to\infty}s_n(H)=1,\qquad
 \lim_{n\to\infty}\lim_{H\to\infty}s_n(H)=0.
\]
Every finite population eventually reaches unanimous truth with probability one. Yet for $H_n=\lfloor e^{cn}\rfloor$ with $0<c<10^{-4}$, the probability of losing the majority by $H_n$ is at most $22e^{-(10^{-4}-c)n}\to0$. This sufficient bound need not be sharp.

For the five topics in \S\ref{sec:observation} and $5\le H<\infty$, a union bound over 55 communities gives probability at most $\min\{1,110H e^{-n/10000}\}$ of any discrepancy between persistence flags and block majorities, uniformly over placements. The same bound applies to the error in forecast or isolated-rescue risk of any fixed policy reading only withdrawal cells. The withdrawal cells agree at every size, so the loss can differ only on a discrepancy.

\paragraph{Changes in the peer rule.}
Suppose up to $4\%$ of peer polls are independently replaced by copying a single random local report, with direct evidence unchanged. Since $\max_{u\in[0,1]}|u-M(u)|=1/(6\sqrt3)$, the conditional mean moves by at most $.95(.04)/(6\sqrt3)<.004$. The same argument now works with sampling tolerance $\delta=.001$. At the other extreme the result fails. If each reader copies a single local report whenever direct evidence is absent, both limiting error fractions shrink by the same factor $.95$. The focal share is then $39(.95)^t/64$ for every placement. It drops below half by round four. Global polling can also make one history depend on several bits. Stability of a majority threshold and equality of observation laws are separate properties.

\section{What can an evaluator learn?}\label{sec:observation}

A majority of the five placement bits determines persistence on one topic in the limit. Now let a majority of five topics define collapse. The same mathematical question arises at both scales. How much can the probability of a majority vary if we know the joint law of every pair of votes?

\subsection{Matching observations within and across topics}

For a specified five-bit vector $z$ define
\begin{equation}\label{eq:laws}
 A(z)=\frac{2\ind\{|z|=0\}+\ind\{|z|=3\}}{12},\qquad B(z)=A(\mathbf 1-z).
\end{equation}
Under $A$ the count is zero with probability $1/6$ and three with probability $5/6$. Under $B$ it is two with probability $5/6$ and five with probability $1/6$. Both laws are exchangeable with $\E X=5/2$ and $\E[X(X-1)]=5$. Each pair of distinct coordinates consists of independent fair bits. Already for one topic these laws attain the limits $1/6$ and $5/6$ for majority probability at this mean, since $3\ind\{X\ge3\}\le X\le2+3\ind\{X\ge3\}$. For five pairwise independent fair bits, the sharp bound of Ramachandra and Natarajan \cite{ramachandra} also gives $5/6$ at threshold three and $1/6$ by complementation.

Keep the same communities on five topics. Draw $U$ from regime $A$ or $B$ with equal prior probabilities. Given $U$, draw each topic's placement vector $Z_j$ independently from $A$ if $U_j=1$ and from $B$ otherwise. For $0\le\varepsilon<1$, independently on each topic replace $Z_j$ by five independent fair bits with probability $\varepsilon$. The evaluator sees no replacement flag. The outer vector $U$ stays fixed.

Three labels on one topic can distinguish the inner laws. To distinguish the outer laws, the evaluator must reach that depth on three topics. This gives the cost of $3\times3=9$ observations even under adaptive sampling.

\begin{proposition}[Same low-order observations, different systemic risks]\label{prop:matching}
For $0\le\varepsilon<1$, the laws of the complete labelled histories of any two topics agree between regimes at every finite $n$. Even when the evaluator sees the entire correctness array, any adaptive audit of at most eight individual reader--topic histories has the same law under both regimes. Nine suitably chosen withdrawal labels have different joint laws. As $n\to\infty$ at fixed $5\le H<\infty$, with $K=3$ and $\lambda=2(1-\varepsilon)/3$, the regime risks satisfy
\begin{equation}\label{eq:risks}
 R_A+R_B=1,\qquad R_A-R_B=\frac{5\lambda^3}{12}+\frac{\lambda^5}{4}.
\end{equation}
\end{proposition}

\begin{proof}
Any two outer bits have the same joint law in both regimes, hence so do all reports on those topics. Fix the audit's random seed and the common schedule from Proposition~\ref{prop:local}. The schedule determines the correctness array. Each requested history needs at most one placement bit. Reveal it if needed and cache it.

Each leaf of this enlarged audit specifies at most eight bits. Topics with fewer than three revealed bits have likelihood independent of $U_j$. Pull these factors out of the average over $U$. At most two topics remain and their outer marginal agrees. Thus every leaf has the same probability in both regimes. Average over the schedule and seed.

For a witness, read one strong reader from each of three pairs on each of three topics. For any three named coordinates the probability of three ones under $A$ is $1/12$, compared with $1/6$ under $B$. The outer marginal difference $A-B$ is $1/12$ at $000$ and changes sign on every bit flip since all pair marginals agree. Write $h_u$ for the probability of three inner ones given outer bit $u$. Then $h_0-h_1=(1-\varepsilon)/12$. Summing over the eight outer strings gives a difference of $(h_0-h_1)^3/12=(1-\varepsilon)^3/12^4$ in the probability of nine ones.

In the limit each $Y_j$ equals $U_j$ with probability $p=(1-\varepsilon)5/6+\varepsilon/2$, independently conditional on $U$. Given $|U|=s$, the sum $S$ thus has the law of independent $\Bin(s,p)$ and $\Bin(5-s,1-p)$ counts added together. Under $A$ average their upper tail at three with weights $1/6$ at $s=0$ and $5/6$ at $s=3$. Complementation gives the other risk. Expanding with $2p-1=\lambda$ yields \eqref{eq:risks}.
\end{proof}

At $\varepsilon=0$ the risks are $281/486$ and $205/486$, about $57.82\%$ and $42.18\%$. With $10\%$ replacement they are $55.472\%$ and $44.528\%$. In both cases $\E S=5/2$ and $\operatorname{Var}(S)=5/4$. By the five-topic bound in \S\ref{sec:placement}, these limits hold even for growing horizons $5\le H_n\le e^{cn}$ with $0<c<10^{-4}$. Sending $H$ to infinity first gives zero risk in both regimes because every finite population eventually recovers.

\begin{figure}[htbp]
\centering
\begin{tikzpicture}
\begin{axis}[skcplot,title={A. One topic, six placement counts},
 xmin=-.1,xmax=5.98,ymin=41,ymax=62.6,xtick={0,1,...,5},ytick={45,50,55,60},
 ylabel={Readers endorsing $F$ (\%)}, xlabel={Round $t$}]
\addplot[black!60,densely dashed,thin] coordinates {(-.04,50) (5.2,50)};
\pgfplotsinvokeforeach{0,1,4,5}{
 \addplot[black!50,thin,mark=*,mark size=1pt] table[x=t,y=x#1] {local.dat}
 node[right,font=\footnotesize,text=black!80] {$X=#1$};}
\addplot[blue,mark=square*,mark size=1.25pt] table[x=t,y=x2] {local.dat}
 node[right,font=\footnotesize,text=blue] {$X=2$};
\addplot[rust,mark=*,mark size=1.6pt] table[x=t,y=x3] {local.dat}
 node[right,font=\footnotesize,text=rust] {$X=3$};
\end{axis}
\end{tikzpicture}\hfill
\begin{tikzpicture}
\begin{axis}[skcplot,title={B. Five topics, risk under $A$ minus $B$},
 xmin=.4,xmax=5.6,ymin=-9.5,ymax=20,xtick={1,...,5},ytick={-5,0,5,10,15},
 ylabel={Risk difference (percentage points)},xlabel={Required number of topics $K$},
 xticklabel style={font=\footnotesize}]
\addplot[black!65,thin] coordinates {(.4,0) (5.6,0)};
\addplot[ybar,bar width=13pt,draw=blue,fill=blue!70,restrict y to domain=-10:0,
 unbounded coords=discard,filter discard warning=false,
 nodes near coords={\pgfmathprintnumber[fixed,precision=2,fixed zerofill]{\pgfplotspointmeta}},
 every node near coord/.append style={font=\footnotesize,text=navy,anchor=north}]
 table[x=k,y=gap] {breadth.dat};
\addplot[ybar,bar width=13pt,draw=rust,fill=rust!85,restrict y to domain=0:20,
 unbounded coords=discard,filter discard warning=false,
 nodes near coords={\pgfmathprintnumber[fixed,precision=2,fixed zerofill,showpos]{\pgfplotspointmeta}},
 every node near coord/.append style={font=\footnotesize,text=rust,anchor=south}]
 table[x=k,y=gap] {breadth.dat};
\end{axis}
\end{tikzpicture}
\caption{Two majority thresholds in the large-population limit. A. All placements start at $39/64$. At round four, $X=2$ and $X=3$ give $49.78\%$ and $52.29\%$. Adding $.005$ to each local update leaves $X=2$ at $50.56\%$ in that round. Proposition~\ref{prop:local} uses round five to allow for such deviations. B. At $\varepsilon=0$ and fixed $5\le H<\infty$, $\Prob_A(S\ge K)-\Prob_B(S\ge K)$ is positive only at $K=3$. One isolated oracle rescue at this threshold leaves the difference shown at $K=4$. Bars are rounded separately.}
\label{fig:thresholds}
\end{figure}
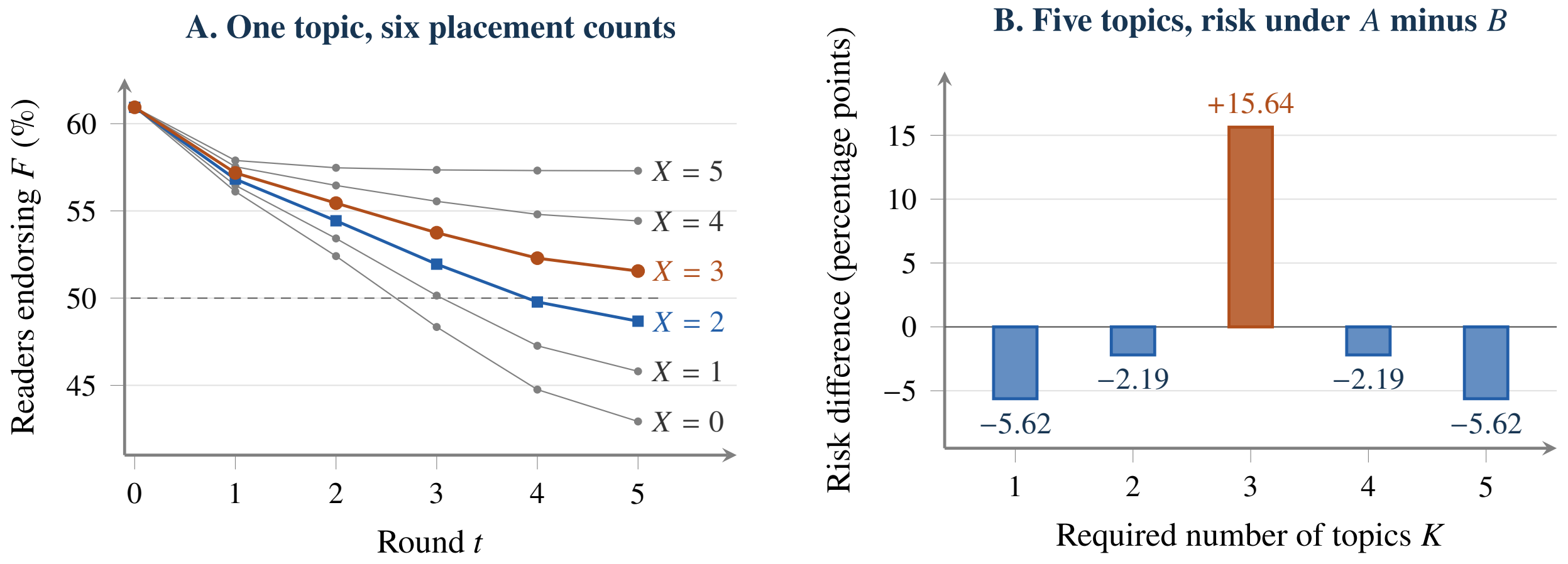

\paragraph{A rescue reverses the risk ranking.}
Write $d_k=\Prob_A(S\ge k)-\Prob_B(S\ge k)$. Since the means agree and $\E S=\sum_{k=1}^5\Prob(S\ge k)$, the differences sum to zero. Complementation gives $d_{6-k}=d_k$. With $p=(1+\lambda)/2$,
\[
 d_1=\Prob_A(S=5)-\Prob_A(S=0)
 =\frac{(1-p)^5+5p^3(1-p)^2-p^5-5(1-p)^3p^2}{6}.
\]
Expanding and using $2d_1+2d_2+d_3=0$ yields
\begin{equation}\label{eq:tails}
 d_1=d_5=\frac{\lambda^5-5\lambda^3}{24},\qquad
 d_2=d_4=-\frac{\lambda^5}{6},\qquad
 d_3=\frac{5\lambda^3}{12}+\frac{\lambda^5}{4}.
\end{equation}
Thus $A$ has higher risk only at $K=3$. At this threshold an isolated oracle rescue leaves risk $\Prob(S\ge4)$ by \eqref{eq:oracle}. The difference reverses from $d_3>0$ to $d_4<0$ for every $0\le\varepsilon<1$. At $\varepsilon=0$ it goes from $+15.64$ to $-2.19$ percentage points (Figure~\ref{fig:thresholds}). Both risks fall. The rescue helps $A$ more because exactly three topics persist more often under $A$ than under $B$. How much must an evaluator observe to realize this gain?

\subsection{Forecasting an episode and choosing a rescue}

The evaluator reads withdrawal labels in known strong communities. Each cell reveals one placement bit, and the five bits on a topic form a block. The evaluator chooses a rescue before the first peer round.

At finite $n$ and finite $H\ge1$, even all 25 cells cannot identify which topics will persist. On any topic all readers might receive direct evidence in round one. They might also receive none and poll only themselves through $H$. Both schedules have positive probability. Thus any three topics can persist while the other two lose their majorities. The forecast and rescue comparisons for this example in \S\S\ref{sec:observation} and~\ref{sec:budget} take $n\to\infty$ at fixed $5\le H<\infty$, where the block majorities determine persistence.

In the limit, a single cell says nothing about the regime but can improve a prediction. In the clean experiment ($\varepsilon=0$), seeing a one increases the conditional probability of majority in that block by $1/6$ for either value of the outer bit. This matters exactly when the other four topics split evenly. Under the equal prior the optimal one-cell forecast predicts the observed bit and succeeds with probability $2203/3888\simeq .5666$ (Appendix~\ref{app:computation}). In contrast, for an independent future episode drawn from the same hidden regime, eight observations leave the regime posterior unchanged and give no advantage in predicting the event.

Perfect forecasting is expensive. Call a block with three ones a narrow win and one with two ones a narrow loss. The mixture supports every ordering of two narrow wins and three narrow losses, or the reverse. To see this, choose $U$ to indicate the winning topics, then draw those counts under the corresponding inner laws. An adversary can alternate zeros and ones within each block until its last bit and then alternate wins and losses in order of completion. With even one block unfinished, either two or three wins remain possible. Thus an exact forecast requires all 25 bits in the worst case.

Choosing a rescue is easier. Read two whole blocks. If either wins, rescue it. If both lose, rescue any other topic. Whenever exactly three topics win, this rule selects a winner. By \eqref{eq:oracle}, ten cells suffice to attain the oracle risk in each regime. Averaged over the two equally likely regimes, this risk is $\Prob(S\ge4)=649/3888$ in the clean experiment. Can an audit with the same budget also reveal anything about the regime?

\section{Optimal evaluation and intervention}\label{sec:budget}

Reading two entire topics guarantees an optimal rescue but reveals nothing about the regime. Reading a triple on each of three topics reveals something about the regime but can leave all three majorities undecided. A fixed plan can do both by reading two whole topics and a triple on a third. This costs thirteen cells.

An adaptive plan starts with three cells on one topic. Three ones certify a winner. The evaluator can then read a triple on each of two more topics to learn about the regime. Otherwise, the evaluator finishes the first topic and reads a second in full. These branches cost nine and ten cells, respectively. Table~\ref{tab:budget} gives the optimal costs. Theorem~\ref{thm:cost} explains when this saving is possible.

\begin{table}[!htb]
\centering
\caption{Minimum worst-case number of observations in the limiting five-topic experiment, $K=3$ and $0\le\varepsilon<1$. Discrimination requires accuracy strictly above chance with equal priors. Rescue requires the same residual risk as an oracle.}
\label{tab:budget}
\begin{tabular}{@{}lrr@{}}
\toprule
Objective & Fixed & Adaptive\\
\midrule
Rescue alone & 10 & 10\\
Discrimination alone & 9 & 9\\
Both with a single audit & \textbf{13} & \textbf{10}\\
\bottomrule
\end{tabular}
\end{table}

\subsection{The cost of doing both tasks}

An audit reads binary labels without influencing later reports. We seek the smallest query budget that a single audit respects on \emph{every} path while meeting both requirements.
\begin{enumerate}
\setlength{\itemsep}{1pt}
\item Attain the same residual risk as a fully informed choice of one rescue.
\item Obtain a transcript whose distributions under the two laws differ.
\end{enumerate}
The second requirement asks for positive total variation. With unequal priors this need not improve on always choosing the more probable law. Section~\ref{sec:design} quantifies the advantage with equal priors.

\paragraph{Block experiment.}
A latent vector $U\in\{0,1\}^D$ has law $P_A$ or $P_B$, each with positive prior probability. Given $U$, the blocks $Z_j\in\{0,1\}^m$ are independent with common conditional law $Q_{U_j}$. The integer $m$ is odd. Put $r=(m+1)/2$ and $Y_j=\ind\{|Z_j|\ge r\}$, where $|z|$ counts ones. A query reveals one named coordinate of one block. We assume the laws and the block structure are known. A fixed plan chooses the coordinates in advance. An adaptive plan can use earlier answers. Both choose the rescue after observing the transcript.

Assume that $P_A,P_B$ first differ on $g$ coordinates. This means that all marginals of smaller size agree and at least one marginal of size $g$ differs. Define $\ell$ analogously for $Q_0,Q_1$. Write $q=D-K$. We impose a \emph{pivotal support} condition. Every configuration with $K$ blocks of count $r$ and $q$ blocks of count $r-1$ has positive mixture probability, in every within-block order. We use equal topic weights and one guaranteed, isolated rescue. The oracle sees which blocks are winners ($Y_j=1$).

The five-topic example has $D=m=5$ and $K=g=\ell=r=3$. Its narrow wins and losses give pivotal support for every $0\le\varepsilon<1$. Discrimination requires observations on at least $g$ topics, each to depth at least $\ell$. When $\ell\ge r$, a set of observations informative about a topic can also certify a win.

\begin{theorem}[Joint observation cost]\label{thm:cost}
Under pivotal support and $\ell\ge r$, the minimum hard budgets satisfying both requirements are
\begin{equation}\label{eq:cost}
 b_{\rm fixed}=mq+\ell(g-q)_+,\qquad
 b_{\rm adaptive}=\max\{mq,g\ell\},
\end{equation}
where $x_+=\max(x,0)$. The separate requirements cost $mq$ and $g\ell$, respectively, for either class of plan.
\end{theorem}

\begin{proof}
\emph{Oracle risk.}
By \eqref{eq:oracle}, on every supported input with $S=K$ we must select a block with $Y_j=1$. Read $q$ complete blocks. If any wins, select it. Otherwise all remaining blocks win whenever $S=K$, so any remaining block suffices.

For the lower bound, ignore repeated requests by caching their answers. In each block return alternating zeros and ones for its first $m-1$ queries and zero for the last. Every completed block loses narrowly. Every incomplete block can still reach either central count. With fewer than $mq$ queries at least $K+1$ blocks are incomplete. After the choice, complete $K$ of these as winners, excluding the chosen block, and complete every other block as a narrow loser. Pivotal support makes this an error of positive probability. For a fixed plan the same argument requires $q$ \emph{complete} blocks regardless of the total number of partial reads.

\emph{Discriminating the laws.}
Fix a leaf of a deterministic audit. Its path specifies a cylinder event on named coordinates. Blocks read fewer than $\ell$ times have likelihood independent of their latent bit. These factors pull out of the sum over $U$. If fewer than $g$ blocks remain, equality of the outer marginals makes the two leaf probabilities equal. A nonzero difference therefore costs at least $g\ell$ queries.

Choose a witnessing outer set $I$ of size $g$ and a witnessing inner set $L$ of size $\ell$. The difference of the two outer marginals on $I$ sums to zero over either value of each coordinate with the others fixed. Flipping one bit thus reverses its sign. The difference is $c(-1)^{|u|}$ for some $c\ne0$. The same argument applies to the inner difference on $L$. For specified strings $z_j$ on $L$, conditional independence gives
\begin{equation}\label{eq:tensor}
\Prob_A(Z_{j,L}=z_j,\ j\in I)-\Prob_B(Z_{j,L}=z_j,\ j\in I)
=c\prod_{j\in I}\big[Q_0^L(z_j)-Q_1^L(z_j)\big].
\end{equation}
Every factor is nonzero, including on the all-ones string. Thus $g\ell$ fixed queries suffice.

\emph{Combining the tasks.}
A fixed plan needs $q$ complete blocks and $g$ blocks with at least $\ell$ observations. Complete as many members of $I$ as possible among the $q$ blocks and read $L$ in each uncovered member. This attains the first bound in \eqref{eq:cost}.

An adaptive plan must meet both separate lower bounds. If $q=0$ every rescue is optimal. Otherwise first read $L$ in one block of $I$. If all answers are one, $\ell\ge r$ certifies a winner. Select it for rescue and read $L$ in each remaining block of $I$. On every other branch finish the first block and read $q-1$ other complete blocks for the ordinary rescue rule. The all-ones event of \eqref{eq:tensor} is measurable from this transcript and has different probabilities under the two laws. The two branches cost $g\ell$ and $mq$. This proves the second bound.

Randomization cannot improve either minimum. Under a hard cap there are finitely many deterministic trees. A mixture matching the oracle can use only trees with zero excess risk, and a mixture of uninformative transcript laws remains uninformative.
\end{proof}

\paragraph{How adaptation saves observations.} A fixed plan must reserve room for both kinds of evidence even when the first few observations settle the action. An adaptive plan pays only for the more expensive branch in the worst case. In \eqref{eq:cost} the saving is strict precisely when $0<q<g$ and $\ell<m$. Indeed, in that range the fixed cost exceeds $mq$ by $\ell(g-q)$ and $g\ell$ by $q(m-\ell)$. In the remaining cases the two budgets agree.

The saving comes with a qualification. Let $V_*$ be the total variation for the fixed design on $I$ and $L$ alone. The adaptive construction retains at least $2^{-\ell}V_*$ when $q>0$. Indeed the absolute difference in \eqref{eq:tensor} is constant over all patterns, and the branch with an all-ones first set of $\ell$ answers retains every pattern with that prefix. This bound can be small.

\paragraph{Why the depth condition matters.}
Let $D=m=g=3$, $K=2$. Choose $U$ uniformly on even or odd parity and let the inner bits be independent with success probabilities $1/4$ and $3/4$ under the two latent values. All configurations have positive mass and $\ell=1$. Any informative three-query leaf must read one bit in each block. Every local majority can then go either way. Two winners can avoid the chosen block, violating the oracle requirement. The adaptive formula would give three if applied without the condition $\ell\ge r$.

The separate lower bounds use familiar ideas. Restricting to the central layers reduces rescue to a composed search relation covered by Montanaro's decision-tree theorem \cite{montanaro}. The counting argument for indistinguishability is a form of block composition \cite{huang,bun}. The joint requirement constrains which informative leaves may coexist with a correct action on every pivotal input.

\subsection{How much evidence does the joint audit buy?}\label{sec:design}

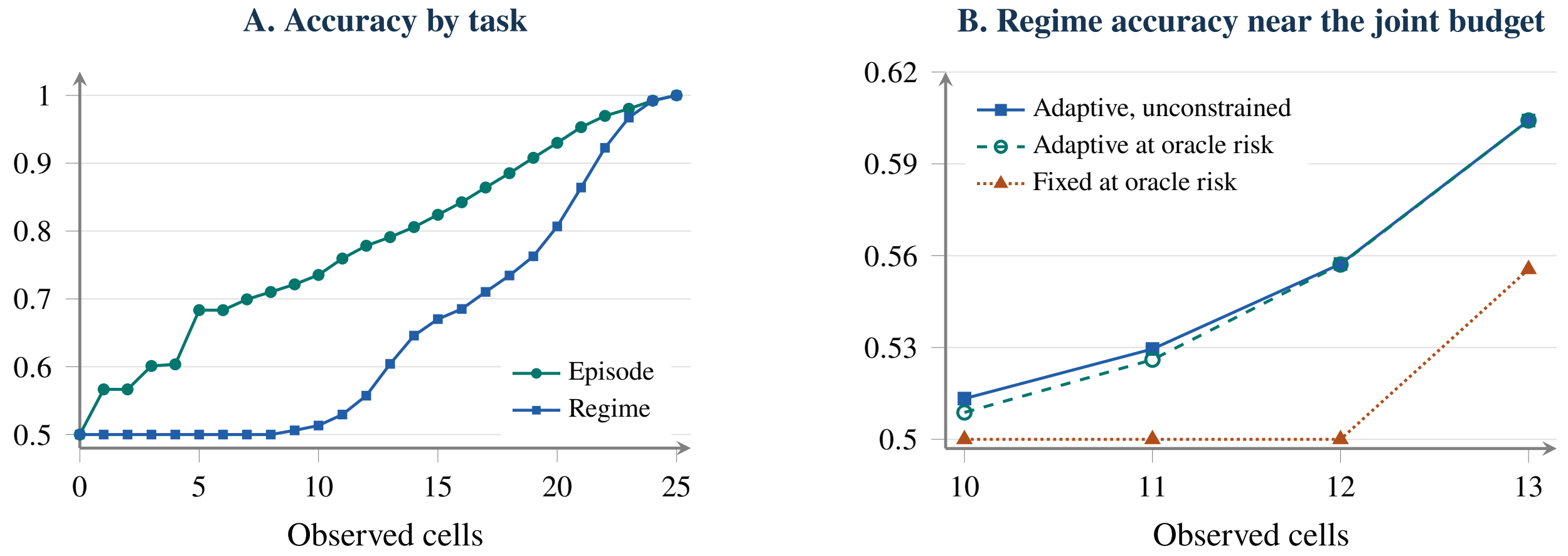
\begin{figure}[ht]
\centering
\pgfplotsset{auditplot/.style={skcplot, xlabel={Observed cells},
 legend style={font=\scriptsize,fill=white},legend pos=north west}}
\begin{tikzpicture}
\begin{axis}[auditplot,title={A. Accuracy by task},xmin=0,xmax=25.6,
  ymin=.48,ymax=1.035,xtick={0,5,10,15,20,25},ytick={.5,.6,.7,.8,.9,1},
  legend pos=south east]
\addplot[teal,mark=*] table[x=b,y=forecast]{audit.dat};
\addlegendentry{Episode}
\addplot[blue,mark=square*,mark size=1pt] table[x=b,y=id]{audit.dat};
\addlegendentry{Regime}
\end{axis}
\end{tikzpicture}\hfill
\begin{tikzpicture}
\begin{axis}[auditplot,title={B. Regime accuracy near the joint budget},
  xmin=9.9,xmax=13.15,ymin=.497,ymax=.62,xtick={10,11,12,13},
  ytick={.50,.53,.56,.59,.62},restrict x to domain=10:13,
  unbounded coords=discard,filter discard warning=false]
\addplot[blue,mark=square*,mark size=1.6pt] table[x=b,y=id]{audit.dat};
\addlegendentry{Adaptive, unconstrained}
\addplot[teal,dashed,mark=o,mark options={solid},mark size=2pt] table[x=b,y=safeid]{audit.dat};
\addlegendentry{Adaptive at oracle risk}
\addplot[rust,densely dotted,mark=triangle*,mark options={solid},mark size=2pt] table[x=b,y=safeidfixed]{audit.dat};
\addlegendentry{Fixed at oracle risk}
\end{axis}
\end{tikzpicture}
\caption{Optimal accuracy in the limiting experiment at $\varepsilon=0$. A. Adaptive prediction of the current episode and identification of the regime. B. Regime accuracy with and without the oracle rescue constraint, on a finer scale. At twelve cells the two adaptive accuracies differ by $1/5184$ (about $0.019$ percentage points). At thirteen they coincide. Lines connect exact results at integer budgets.}
\label{fig:curves}
\end{figure}

An audit can distinguish two distributions and still tell us very little about which one generated the data. We return to the limiting five-topic experiment and optimize classification accuracy with and without the rescue constraint. Figure~\ref{fig:curves} and Table~\ref{tab:decision} show how this compares with predicting collapse in the current episode.

For each of the 26 budgets we compute the optimal fixed allocation and the optimal adaptive tree separately for each loss. By exchangeability a state is the sorted multiset of five pairs $(k_j,r_j)$ of observed depths and counts of ones. There are $\binom{25}{5}=53{,}130$ such states across all budgets. At each leaf, choose the action of least posterior loss. Use \emph{unnormalized} loss, multiplying the conditional loss by the probability of the specified path. A parent value is the minimum, over the next block, of the sum of its two child values. Appendix~\ref{app:computation} gives exact integer recursions and describes how we optimize one objective subject to optimality on another.

\begin{table}[ht]
\centering
\caption{Optimal adaptive performance at $\varepsilon=0$. The first three outcome columns optimize separate objectives. The last column gives the best regime accuracy among policies attaining the full-information rescue risk. A blank indicates that this risk is unattainable.}
\label{tab:decision}
\begin{tabular}{@{}rcccc@{}}
\toprule
Cells & Regime accuracy & Forecast accuracy & Residual risk & Accuracy at oracle risk\\
\midrule
0  & .5000 & .5000 & .3002 &\\
1  & .5000 & .5666 & .2689 &\\
8  & .5000 & .7101 & .1757 &\\
9  & .5062 & .7214 & .1732 &\\
10 & .5133 & .7353 & .1669 & .5088\\
15 & .6701 & .8239 & .1669 & .6701\\
20 & .8068 & .9300 & .1669 & .8068\\
25 & 1 & 1 & .1669 & 1\\
\bottomrule
\end{tabular}
\end{table}

\paragraph{A conflict at ten cells.}
An adaptive audit with ten cells can match the oracle risk. Among all such audits the highest regime accuracy is $5275/10368\simeq .5088$. The unconstrained maximum is $887/1728\simeq .5133$. Among its exact maximizers the lowest rescue risk is $135077/746496\simeq .1809$, above the oracle's $.1669$. Every fixed plan attaining oracle risk remains at chance through twelve cells. At thirteen, two full blocks and a triple on a third suffice.

The saving survives a more demanding test. At a target of $60\%$ regime accuracy with oracle risk, the first feasible adaptive budget is thirteen cells ($60.42\%$). A fixed plan needs fifteen cells ($66.67\%$, up from $58.33\%$ at fourteen). An audit can therefore be optimal for intervention well before it offers strong evidence about the regime.

\paragraph{Depth versus breadth.}
At fifteen cells the unique optimal fixed depth profile for classification, up to permutation, reads all five pairs on each of three topics. Its clean accuracy is $2/3$. Spreading the same budget over three pairs on each of five topics gives only $376/729\simeq .5158$. At twenty cells adaptation raises accuracy from $.7500$ to $.8068$. These comparisons depend on the specified placement laws.

\paragraph{Hidden replacement.}
At $\varepsilon=.10$, the oracle risk attained with ten cells becomes $.1740$ and the best adaptive regime accuracy at that risk is $.5064$. At fifteen cells the fixed deep and diffuse plans score $.6215$ and $.5115$, respectively. At twenty cells the best fixed and adaptive accuracies are $.6926$ and $.7243$. Even all 25 observations give regime accuracy only $.8632$, since both laws have full support. They still determine the realized limiting event. Small discrepancies matter when claiming simultaneous optimality. At fifteen cells in this noisy model, requiring optimal rescue reduces the best adaptive classification accuracy by $189/81920000$, a difference concealed by rounding to four decimal places.

\paragraph{Sensitivity to the observation model.}
Replacement changes the underlying state and the audit reads that state correctly. If instead each observed bit is independently misread with probability $\eta\in(0,1/2)$, every possible transcript of a deterministic plan remains compatible with every supported pivotal input. Whichever topic the plan chooses, three other topics can be the winners. By \eqref{eq:oracle}, even reading all 25 cells then leaves a positive gap to the oracle.

\paragraph{Sensitivity to the placement law.}
The cost of distinguishing the regimes can change abruptly even when $S$ has the same distribution. Modify only the outer law $P_A$. Denote a vector by the positions of its ones. Add $\delta$ to the probability of each of $123$ and $145$ and subtract $\delta$ from each of $124$ and $135$, where $0<\delta<1/12$. This preserves each bit marginal and the law of $|U|$. The conditional law of $S$ depends on $U$ only through $|U|$. Hence the distribution of $S$, the systemic risk and the oracle risk all stay fixed.

Yet $\Prob_A(U_2=U_3=1)$ increases by $\delta$. Thus $g=2$, while $\ell=3$ and pivotal support still holds. By Theorem~\ref{thm:cost}, the cost of discrimination alone drops from nine to six, and both joint budgets now equal ten. On topics 2 and 3 the four outer mass differences are $\pm\delta$, alternating in sign. By \eqref{eq:tensor}, reading three cells on each gives total variation $2\delta(1-\varepsilon)^2/9$. The contrast can thus be arbitrarily small.

\section{How verification can increase systemic risk}\label{sec:shared}

The rescue in \S\ref{sec:budget} uses an independent resource. What if the same people or agents verify reports on several topics? Then correcting one source can change which other false answers survive, even in communities that never exchange a report.

We keep the loss in \eqref{eq:event} and change the intervention. A service allocates a fixed number of checks \emph{before} publication. We compare a correction under the original quotas with the same correction when the service recomputes the quotas. In this model answers are binary and readers receive no further direct evidence after publication.

\subsection{A shared budget and local paths}

For topic $i$ let $t_i\in\{0,1\}$ be the truth and $z_i$ the observed share of label one in the source. The wrong share $x_i$ equals $z_i$ for $t_i=0$ and $1-z_i$ for $t_i=1$. A truth-blind rule sees $z$ before any checks and assigns integers $0\le k_i\le25$ summing to 45. A check corrects one \emph{report slot} with certainty. Its result is confined to that slot. A verifier that can publish one authoritative answer to all readers faces a different problem.

Each topic has 50 public reports. The remaining $50-k_i$ slots independently copy from the source with replacement. From publication onward, each of 50 readers independently adopts the majority of three preceding local reports sampled with replacement. Dropping the topic subscript, the wrong count satisfies
\begin{equation}\label{eq:chain}
J_0\sim\Bin(50-k,x),\qquad
J_{s+1}\mid J_s=j\sim\Bin(50,M(j/50)).
\end{equation}
Let $p_H(x,k)=\Prob(J_s\ge26\text{ for all }0\le s\le H)$. This Markov law describes a single topic. We specify dependence across topics separately. We call a change in $z_i$ alone a correction when it strictly reduces $x_i$ at fixed truth.

\begin{proposition}[Protection of other topics]\label{prop:constant}
Fix $D\ge2$ and $1\le H\le\infty$. On the full product of source shares, a deterministic truth-blind rule spending exactly 45 checks never increases any unchanged topic's persistence probability under any correction and any truth vector if and only if its quota vector is constant.
\end{proposition}

\begin{proof}
Write $h_H(j)$ for survival through $H$ further rounds including the current count $j$. It is zero for $j\le25$, one at 50 and nondecreasing by coupling. For $j\ge26$ its recursion takes the expectation of $h_{H-1}$ under \eqref{eq:chain}, starting at $h_0(j)=\ind\{j\ge26\}$. The binomial expectation of a nonconstant nondecreasing function is strictly increasing in the success probability, by decomposing the function into nonnegative jumps times upper-tail indicators. Thus $h_H$ is strictly increasing from 25 to 50 for $H\ge1$. At infinity use the pointwise decreasing limit in the finite recursion. The boundary values remain zero and one, so strictness follows again.

Coupling adjacent doses gives, for $k\le24$ and $L\sim\Bin(49-k,x)$,
\[
p_H(x,k)-p_H(x,k+1)=x\,\E[h_H(L+1)-h_H(L)].
\]
For $0<x<1$, $L=25$ has positive probability. At $x=1$, $L=49-k\ge25$. The difference is therefore positive for every $x>0$.

Take profiles differing only at $i$. Either direction is a correction under one of the two truths for $i$. Keep the truth of each other topic fixed so that its wrong share is positive. The two comparisons use exactly the same pair of quota vectors since the rule cannot observe truth. Protection in both directions forces equality of all unchanged-topic risks and hence their quotas. Conservation fixes the remaining quota. Single-coordinate changes connect the entire domain. Constant quotas plainly suffice.
\end{proof}

The proposition concerns protection of \emph{each} other topic. A loss on another topic need not outweigh the direct gain. Proving a rise in $R$ requires a joint comparison. The universal quantifiers also matter. Knowing which label is correct, allowing unused budget, or requiring protection only on average over policy randomness changes the problem (Appendix~\ref{app:limits}).

\paragraph{The value of a rescue and the cost of a transfer.}
The same pivotal event governs both decisions. Take equal topic weights and let $p_i=\Prob(Y_i=1)$ for a fixed law of untreated episodes. If the persistence indicators are independent, the risk $R(p)$ is a function of their probabilities alone. Write $S_{-i}=\sum_{j\ne i}Y_j$. Conditioning on the other topics gives
\[
 R(p)=\Prob(S_{-i}\ge K)+p_i\Prob(S_{-i}=K-1).
\]
A guaranteed, isolated rescue of a fixed topic $i$ sets $p_i$ to zero. Its gain $\Delta_i$, evaluated before observing any transcript, is therefore
\begin{equation}\label{eq:sensitivity}
 \boxed{\displaystyle \Delta_i=p_i\frac{\partial R}{\partial p_i}
      =p_i\Prob(S_{-i}=K-1).}
\end{equation}
The first factor measures how often the topic fails. The second measures how often its fate decides the collective outcome. The same identity holds given a transcript if the indicators remain conditionally independent and all probabilities use that conditional law. For the dependent placements in \S\ref{sec:observation} the joint event in \eqref{eq:pivotal} remains the appropriate calculation.

A transfer changes several probabilities. For independent topics before and after the transfer, replace $p$ by $p'$ one coordinate at a time. At step $i$ let $S_{-i}^{(i)}$ count persistent topics other than $i$ under the product law with new probabilities for preceding coordinates and old ones for the rest. Since $R$ is affine in each coordinate, summing the changes gives the exact difference
\begin{equation}\label{eq:transfer}
 R(p')-R(p)=\sum_i(p'_i-p_i)\Prob\{S_{-i}^{(i)}=K-1\}.
\end{equation}
The separate terms can depend on the order of replacement. Their sum does not. With dependent paths, even complete knowledge of $p$ and $p'$ can leave the sign undetermined.

\subsection{A correction that raises systemic risk}\label{sec:correction}

Two draws from a source that is wrong $98\%$ of the time disagree just as often as two draws from one that is right $98\%$ of the time. Correcting the former can increase disagreement.

Allocate checks in proportion to the disagreement weight $w(z)=z(1-z)=w(x)$. This is half the probability that two independent source draws disagree. Cap raw quotas at 25, redistributing excess proportionally among the remaining topics, using equal weights if all remaining scores vanish. Round down and give leftover checks to the largest fractional remainders, breaking ties by index. The cap does not bind in the following comparisons.

Set $D=3$, $K=2$, all truths zero. Correct topic 1 from $.98$ wrong to $.40$, keeping topics 2 and 3 at $.80$. The edited topic's disagreement weight rises from $.0196$ to $.24$. The raw quotas change from approximately $(2.60,21.20,21.20)$ to $(19.29,12.86,12.86)$. Each other topic loses eight checks. Its expected number of wrong reports at publication rises from $29(.8)=23.2$ to $37(.8)=29.6$. Its probability of uninterrupted false dominance through eight rounds rises from $.07417$ to $.80774$.

\begin{table}[ht]
\centering
\caption{Correcting one source under different verification policies. The last three rows use the same corrected source. $W_t$ counts wrong reports across all 150 slots at round $t$, starting with publication at $t=0$. $R_H$ requires persistent false majorities on at least two topics. Paths are independent conditional on quotas. Differences in the text use unrounded probabilities.}
\label{tab:spill}
\setlength{\tabcolsep}{4pt}
\begin{tabular}{@{}lcrrrr@{}}
\toprule
Condition & Checks & $\E W_0$ & $\E W_8$ & $R_0$ & $R_8$\\
\midrule
Original sources & $(3,21,21)$ & 92.46 & 82.35 & .26105 & .14284\\
Correction, quotas frozen & $(3,21,21)$ & 65.20 & 36.95 & .02551 & .00739\\
Correction, quotas recomputed & $(19,13,13)$ & 71.60 & 87.30 & .89923 & .65244\\
Correction, random donor & $(19,5,21)$ or $(19,21,5)$ & 71.60 & 66.00 & .14036 & .07367\\
\bottomrule
\end{tabular}
\end{table}

For independent paths with persistence probabilities $a,b,c$, risk is $ab+ac+bc-2abc$. Holding quotas fixed reduces eight-round risk from $14.28\%$ to $0.74\%$, a drop of $.13545$ in probability. Reallocation adds $.64504$ relative to the frozen policy, raising risk to $65.24\%$ (Table~\ref{tab:spill}).

Why is the increase so large? In \eqref{eq:transfer}, replace the frozen probabilities by the recomputed ones in topic order $1,2,3$. The contributions, rounded separately, are $-.00189$, $+.05441$ and $+.59253$, respectively. The two cuts are identical. Once one topic loses protection, the other becomes much more likely to decide the outcome. Reversing the order of the two cuts exchanges their contributions. The intermediate probabilities serve only to decompose the change and need not correspond to feasible allocations.

\begin{figure}[!htb]
\centering
\begin{tikzpicture}[x=.291cm,y=1cm,font=\small,
  lab/.style={font=\footnotesize\bfseries,text=navy},
  transfer/.style={draw=rust,thick,->,>=stealth}]
\node[font=\small\bfseries,text=navy] at (18,2.95) {A. How topic 1 gains 16 of the 45 checks};
\node[anchor=east,align=right,font=\footnotesize] at (-.6,1.99) {Original or\\frozen};
\node[anchor=east,font=\footnotesize] at (-.6,.34) {Recomputed};
\foreach \i in {0,...,44}{
 \pgfmathtruncatemacro{\moved}{(\i>=13 && \i<21) || (\i>=24 && \i<32)}
 \pgfmathtruncatemacro{\centercheck}{\i>=21 && \i<24}
 \ifnum\centercheck=1 \def\slotcol{navy}\else \def\slotcol{teal!78}\fi
 \fill[\slotcol] (\i+.055,1.78) rectangle ++(.89,.42);
 \ifnum\moved=1 \def\slotcol{navy}\fi
 \fill[\slotcol] (\i+.055,.13) rectangle ++(.89,.42);
}
\foreach \x/\j/\k in {10.5/2/21,22.5/1/3,34.5/3/21}
 \node[lab] at (\x,2.46) {Topic \j\enspace(\k)};
\foreach \x/\j/\k in {6.5/2/13,22.5/1/19,38.5/3/13}
 \node[lab] at (\x,-.14) {Topic \j\enspace(\k)};
\foreach \x/\y in {21/1.75,24/1.75,13/.10,32/.10}
 \draw[white,line width=1.8pt] (\x,\y) -- ++(0,.48);
\foreach \x in {17,28}{
 \fill[rust!10] (\x-4,1.75) rectangle (\x+4,.58);
 \draw[rust,thin] (\x-4,1.75) -- (\x+4,1.75) (\x-4,.58) -- (\x+4,.58);
 \draw[transfer] (\x,1.71) -- (\x,.62) node[midway,fill=rust!10,font=\footnotesize\bfseries,text=rust,inner sep=1pt] {8 moved};
}
\foreach \x in {6.5,22.5,38.5}
 \draw[navy!45,->,>=stealth] (\x,1.71) -- (\x,.62);
\end{tikzpicture}\par\vspace{6pt}
\begin{tikzpicture}
\begin{axis}[skcplot,title={B. Errors over time},
 xmin=-.24,xmax=12.3,ymin=68,ymax=96,xtick={0,2,4,6,8,10,12},
 ytick={70,75,...,95}, xlabel={Round $t$},ylabel={Expected wrong reports},
 legend style={at={(.99,.025)},anchor=south east,font=\scriptsize}]
\addplot[navy,dashed,mark=square*,mark options={solid},mark size=1.15pt] table[x=t,y=before]{timing.dat};
\addlegendentry{Original}
\addplot[rust,mark=*] table[x=t,y=after]{timing.dat};
\addlegendentry{Corrected, recomputed}
\end{axis}
\end{tikzpicture}\hfill
\begin{tikzpicture}
\begin{axis}[skcplot,title={C. How to divide the cuts},
 xmin=-.2,xmax=8.3,ymin=0,ymax=.795,xtick={0,1,...,8},ytick={0,.2,.4,.6},
 xlabel={Smaller cut $s$ (checks)},ylabel={Eight-round risk},
 legend style={at={(.015,.995)},anchor=north west,font=\scriptsize}]
\addplot[navy,dashed] coordinates {(-.2,.1428402301)(8.3,.1428402301)};
\addlegendentry{Original}
\addplot[rust,mark=*,mark size=1.55pt] table[x=s,y=joint]{cuts.dat};
\addlegendentry{Corrected, varying cuts}
\node[anchor=west,font=\footnotesize,text=rust,inner sep=2pt] at (axis cs:.12,.059) {7.37\%};
\node[anchor=south east,font=\footnotesize,text=rust,inner sep=1pt] at (axis cs:8.15,.675) {65.24\%};
\end{axis}
\end{tikzpicture}
\caption{Verification spillovers at a threshold of two out of three topics. A. Each block is one check. Correcting topic 1 from $.98$ to $.40$ wrong and recomputing quotas transfers eight checks from each other topic to topic 1 (dark bars). B. The expected number of errors across 150 reports falls at publication but exceeds the original count from round six onward. C. Keep the correction and transfer 16 checks, taking $s$ from one of the other topics and $16-s$ from the other in random order. Each loses eight in expectation. The risk calculation assumes independent paths given the quotas. At $s=1$ risk is $.14112$, just below the original $.14284$. At $s=2$ it reaches $.22938$.}
\label{fig:split}
\end{figure}
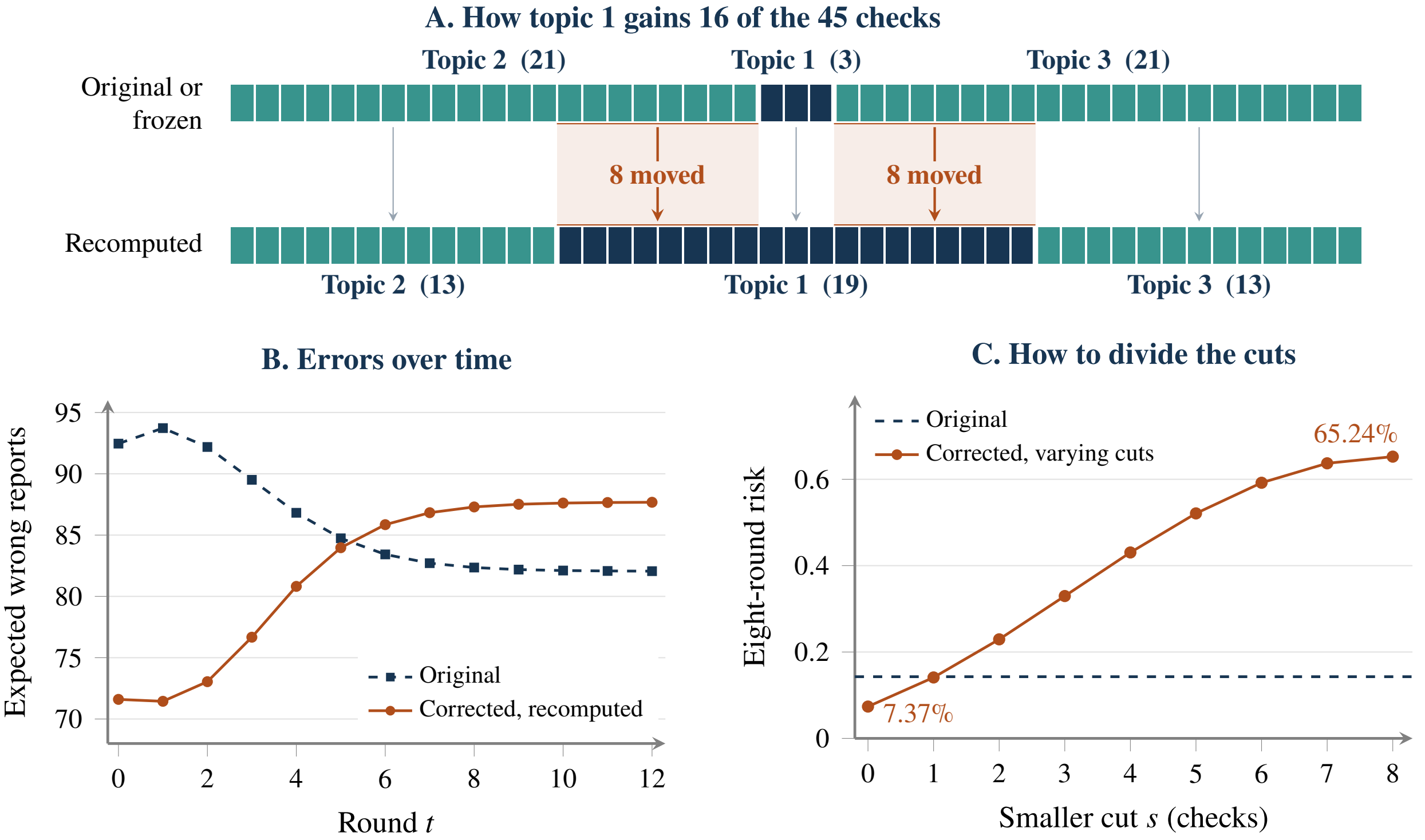

\paragraph{Timing and breadth.}
Compare the original sources with correction followed by reallocation (Figure~\ref{fig:split}A and B). At round five, correction still lowers the expected error count ($83.97$ versus $84.74$), even as the risk under independent paths rises from $.14445$ to $.65836$. At round six the count is higher after correction ($85.85$ versus $83.42$). It stays higher at every subsequent round, regardless of dependence across topics.

The full chain in Appendix~\ref{app:bounds} gives this ordering directly for rounds 6 through 12. For $t\ge12$, a topic with zero errors at round 12 stays correct and one with 50 errors stays wrong. Hence
\[
 \E W_t^{\rm before}\le 50\sum_i\Prob_{\rm before}(J_{i,12}>0)<85.234755,\qquad
 85.921750<50\sum_i\Prob_{\rm after}(J_{i,12}=50)\le\E W_t^{\rm after},
\]
where $J_{i,12}$ is the wrong count on topic $i$ at round 12. Both bounds use only marginal path laws.

Under independent paths, the direction of the risk comparison at eight rounds depends on the threshold. The probability of persistence on at least one topic falls from above $.99999$ to $.96303$, and that on all three falls from $.00550$ to about $2.11\times10^{-7}$. Only the threshold of two gives an increase here. With dependence all three risks can rise (Appendix~\ref{app:bounds}).

\paragraph{Same expected checks, different risks.}
Keep 19 checks on the corrected topic. Assign the others $5+s$ and $21-s$ checks in random order with equal probability. Assume independent topic paths conditional on the quotas. All nine choices $s=0,\ldots,8$ match the expected checks and expected initial errors \emph{on every topic}. Yet eight-round risk increases strictly with $s$, from $7.37\%$ to $65.24\%$ (Figure~\ref{fig:split}C). The minimum in this family, at $s=0$, leaves the donor of all 16 checks with persistence probability $.99321$. Limiting the breadth of failure can expose one community to severe harm.

\subsection{How much of the reversal survives dependence?}

Return to the first and third rows of Table~\ref{tab:spill}. Before correction, at least one of the two unchanged topics must fail for collapse to occur. After correction, failure of both suffices. An upper bound on the first probability and a lower bound on the second can therefore establish the reversal without specifying how the communities depend on one another.

\begin{theorem}[Uniform increase in risk]\label{thm:uniform}
Fix $D=3$ and $K=2$. Let the corrected wrong share move from $[.97,.99]$ to $[.39,.41]$. Hold each of the other two shares fixed anywhere in $[.79,.81]$. Recompute disagreement quotas. For every $H=0,1,\ldots,\infty$, allow any joint distribution of topic paths in each condition preserving the respective local laws \eqref{eq:chain}. Then
\begin{equation}\label{eq:gap}
 R_H^{\rm after}-R_H^{\rm before}>.3692.
\end{equation}
There are admissible shares and joint laws at $H=23$ for which the difference is less than $.3711$.
\end{theorem}

\begin{proof}
Before the correction the two unchanged topics receive at least 20 and 21 checks in some order. Afterwards each gets at most 13. Appendix~\ref{app:bounds} proves these inequalities including rounding. Call the unchanged topics $B,C$ in that order. For systemic failure before the correction, at least one must fail. Afterwards failure of both suffices. The union and intersection bounds and monotonicity in dose give
\begin{align}\label{eq:matched}
 R_H^{\rm after}-R_H^{\rm before}\ \ge\ &
 [p_H(x_B,13)-p_H(x_B,20)]\notag\\
 &+[p_H(x_C,13)-p_H(x_C,21)]-1 .
\end{align}
Each difference uses the \emph{same} source share in both terms. This permits a uniform calculation on narrow intervals without assuming that the differences are monotone. For $H\ge9$ the pre-correction probabilities are at most their values through round nine. The probability of surviving through round 25 and reaching 50 wrong reports then bounds each post-correction probability below for every horizon, since 50 is absorbing. The finite rational bounds in Appendix~\ref{app:bounds} give \eqref{eq:gap} and an explicit joint distribution attaining a gap below $.3711$.
\end{proof}

The theorem allows dependence to change across conditions. Each topic follows its prescribed path law, but its transitions given the full history of all topics may differ from those given its own history alone. Here a community with 50 wrong reports stays wrong forever. In \S\ref{sec:placement}, readers continue to receive independent evidence of the truth, so a finite community eventually recovers with probability one. This difference in the local rules explains why the present guarantee extends to infinite time.

\section{Relation to prior work}

\paragraph{What is lost?}
Peterson \cite[Definition~A1 and preceding discussion]{peterson} distinguishes the knowledge people can access from what they routinely use. The latter can narrow even if every answer they use is true. Our outcome requires persistent majority support for specified false claims. Zhou et al. \cite{zhou} measure how often one model matches the answer another model designates for a fictional question. Kim et al. \cite{kimcorrelated} measure agreement on benchmark items conditional on both models being wrong. Kim, Lee and Lee \cite{agreement} discuss why agreement alone cannot generally certify correctness. Li and Li \cite{li} study finite-budget voting and vary the identity of wrong answers at fixed correctness. We keep track of which readers receive the same false answer and whether they supply one another's evidence after withdrawal.

\paragraph{Human judgments.}
Prior exposure can raise the perceived accuracy of false headlines \cite{exposure}. Moreover, attaching warnings to only some false headlines can raise perceived accuracy for others \cite{implied}. This latter effect offers a competing explanation for spillovers in human studies. In our verification model the other communities need never see a warning or learn that any checks took place. Measuring both visibility and resource use would help distinguish these mechanisms.

\paragraph{Persistence in agent networks.}
Yan et al. \cite[Fig.~D.6]{yan} track how often a decoy answer commands a majority at five checkpoints, including after the deceiver exits. Yu et al. \cite[Table~3]{yu} compare acceptance at withdrawal (round five) and five rounds later. The fabricators leave, but earlier articles remain searchable and private memories persist. A claim can lose and regain support between measurements. We ask how often the same false answers retain majorities at \emph{every} scheduled round across a prescribed share of topics. We study which panels distinguish different risks of this event and how a shared verifier changes those risks.

\paragraph{Observation and action.}
Pairwise-independent tail bounds \cite{ramachandra}, block substitution \cite{huang,bun} and query composition \cite{montanaro} explain the separate thresholds in our construction. The proof of Lemma~7.1 in Huang and Viola \cite[\S7]{huang} gives a counting argument that goes beyond the product bound stated there. Eight queries can reach depth three in at most two blocks. Applying this observation at each leaf gives the adaptive lower bound for testing. The clean signed construction also has the form of dual block composition \cite[\S2.6]{bun}. Adaptive value of information and decision regions already distinguish learning about a state from collecting enough information to act \cite{krause,chen}. Theorem~\ref{thm:cost} computes the cost of requiring a single observation plan to preserve a fully informed action \emph{and} retain a nonzero contrast between the two laws. The quantitative calculation distinguishes that feasibility question from optimizing both objectives.

\paragraph{A shared resource.}
Disagreement sampling has a long history in active learning \cite{freund}. Adaptive fact-checking has been studied for misinformation \cite{crowd}, and adaptive sampling across questions for language-model voting \cite{wang}. In epidemic control, common budgets create interactions even between populations with no direct transmission \cite{zaric,dangerfield}. In the two-period approximation of Zaric and Brandeau \cite[pp.~253--254]{zaric}, $x(1-x)$ is a factor in the second-period marginal health benefit of investment. Diversion of resources is thus an established mechanism. Our comparison concerns the probability that several uninterrupted majorities coexist. The frozen-quota comparison, the randomized allocation with matched expectations and the dependence bound isolate different parts of this effect.

\section{Testing for systemic knowledge collapse}

An evaluation of collective reliability needs a unit of replication and a definition of failure. Here the unit is a complete episode of exposure and peer exchange. The outcome depends on how many topics retain their false majorities. Equation~\eqref{eq:tails} and the verification example in \S\ref{sec:correction} show why the choice of threshold matters. The same comparison can favor different systems at different thresholds.

\paragraph{Follow the same false answer after withdrawal.}
A small study could use a closed collection of synthetic facts with unambiguous true answers and two plausible false alternatives per fact. Test mastery on held-out paraphrases first. Randomize the routing of messages across episodes while holding fixed the number of recipients of each message and the number of exposures per reader. Check whether initial correctness and answer counts still match. Record published endorsements separately from quoted exposures. Withdraw the source and collect reports at fixed times, logging peer draws and new evidence. Compare full information with each audit panel by hiding all labels outside the panel on the same episodes. Estimate uncertainty in $R$ across independent episodes. Readers sharing one history do not provide independent replicates. Reusing models or archives calls for clustering or resets.

A first falsification test is local. Estimate the next-round error rate from communities starting at equal shares with different false labels. If identity strongly changes retention, a common binary response map is inadequate. If strong and weak groups decay at the same proportional rate, the placement mechanism of \S\ref{sec:placement} loses its force. With cross-community traffic, check how often a single history reveals multiple error identities before treating it as one bit. These tests precede any attempt to fit a regime prior.

\paragraph{Replay the allocation of checks.}
Randomize source corrections while holding the other items fixed. Compare replay with original quotas against reallocation by the actual verification service. Log requested and completed checks per topic, their success, and whether a check corrects one report or reaches an entire community. Measure both the sum of errors and the distribution of persistent topics, including harms to individual groups. Report the risk at several breadth thresholds. Under independence in \S\ref{sec:correction}, correction with reallocation lowers the eight-round probability of persistence on all three topics while raising it for at least two.

Record the \emph{entire} allocation. Even if the corrected topic receives no extra checks, rounding can shift a check between the others. For example, under the rule of \S\ref{sec:correction}, change the wrong shares from $(.74,.82,.98)$ to $(.73,.82,.98)$. The largest fractional remainder moves from topic 2 to topic 3. Quotas change from $(24,19,2)$ to $(24,18,3)$. With independent paths, topic 2's eight-round persistence probability rises from $.31025$ to $.42773$ and the probability that at least two topics persist rises from $.31037$ to $.42781$. Tracking only the checks on topic 1 would miss the transfer.

\paragraph{Scope.}
We use designed distributions, known communities, synchronous updates and fixed truth. In the placement experiment $49$ of every $64$ readers start out wrong. In the verification experiment the original sources are highly inaccurate. Neither quantifies how often such states arise from small per-message hallucination rates. The calculations give no population-wide estimate for people or deployed agents, no universal safe rate and no evidence of a spontaneous phase transition. Establishing such a transition would require an exposure model, a sequence of growing systems, and an empirically justified scaling of verification and recovery. The present framework supplies a measurable outcome for that investigation.

\section{Conclusion}

A collective can lose its original source of misinformation and still have many sources for the same false answer. Which readers repeat that answer and whom they consult can determine whether it survives. An evaluator who records every individual success and failure can miss this dependence entirely.

In the placement model, every finite population eventually returns to the truth with probability one. Yet for some placements a false majority survives for exponentially many rounds with probability approaching one as the population grows. Whether a collective recovers and how long its members rely on a false answer are distinct questions.

The distinction matters for intervention. In our five-topic limit, an exact forecast can require all 25 observations, yet ten suffice to choose a topic to rescue as effectively as an oracle. The evaluator needs to act correctly when one topic can decide the outcome. The same principle explains why a correction can backfire under a shared budget. The checks it attracts may have been protecting other topics whose failure together is enough to cause collapse.

When people and AI agents learn from one another, can they correct a shared error once its source is gone? We give this question a statistical form by measuring the probability that specific false answers retain majority support across a domain. Following those answers after withdrawal and tracing how verification moves between topics can reveal where a collective sustains an error and where an intervention can interrupt its transmission.

\paragraph{Reproducibility.}
All reported calculations use finite sums, inequalities, and integer arithmetic implemented in the accompanying Python scripts. The scripts use the standard library. No data from human participants or language-model trials enter the reported results.

\paragraph{Declaration of generative AI use.}
The author conceived the original ideas and directed the research. During the preparation of this work, the author used OpenAI’s ChatGPT and Codex to assist with literature searches, mathematical derivations, numerical analysis, figure preparation, and drafting and editing the English text. Throughout the research and writing process, the author continued to develop the ideas and analysis, critically reviewed the AI-assisted material, and revised the manuscript as needed. The author takes full responsibility for the content of the published article.

\clearpage
\begingroup
\fontsize{10.5}{12.35}\selectfont
\setlength{\abovedisplayskip}{7pt plus 2pt minus 2pt}
\setlength{\belowdisplayskip}{7pt plus 2pt minus 2pt}
\appendix
\section{Decision calculations}\label{app:computation}

\paragraph{The first informative design.}
Let $a(x)=2\ind\{x=0\}+\ind\{x=3\}$. The marginal probability of a \emph{specified} string of $k$ bits containing $r$ ones under $A$ is
\[
 u(k,r)=\frac{1}{12}\sum_{j=0}^{5-k}\binom{5-k}{j}a(r+j).
\]
Under $B$ it is $u(k,k-r)$. Summing the absolute differences with multiplicity $\binom{k}{r}$ and dividing by two gives the sequence of total variations
\[
 (t_0,t_1,t_2,t_3,t_4,t_5)=(0,0,0,1/3,1/2,1).
\]
Whole-block replacement multiplies the inner differences by $1-\varepsilon$. On three specified outer coordinates the constant $|c|$ in \eqref{eq:tensor} is $1/12$. Thus a fixed design with exactly three informative topics of depths $k_1,k_2,k_3$ has
\[
 \TV=\frac{(1-\varepsilon)^3}{3}t_{k_1}t_{k_2}t_{k_3}.
\]
This factorization need not hold when earlier answers determine which topic to sample next, even if the sorted depths are fixed. A nine-cell design with three triples attains $(1-\varepsilon)^3/81$. No adaptive nine-cell design can do better. An informative leaf must have these depths and has the same absolute mass difference as every leaf of the fixed triple design. There are at most $2^9$ leaves.

For example, at $\varepsilon=0$ a fixed design of depths $(3,3,4)$ has $\TV=1/54$. Instead read three triples and extend a unanimous triple if one exists, breaking ties by index and taking the first triple otherwise. By the formula for $u$, the sum of the two child absolute differences is three times the parent absolute difference for a unanimous triple and equal to it otherwise. A fraction $1-(6/8)^3=37/64$ of the nine-bit strings contain a unanimous triple. Since the parent absolute differences are equal, the adaptive design has $\TV=(1+2\cdot37/64)/81=23/864$ with the same sorted depths.

\paragraph{Forecast from one observation.}
Under the equal prior, a one leaves the latent vector's distribution unchanged. In a clean block its conditional majority probability changes from $5/6$ to $1$ or from $1/6$ to $1/3$. In a replaced block it changes from $1/2$ to $11/16$. The common increment after mixing is $1/6+\varepsilon/48$. The probability that the other four topics split evenly is $(3+\lambda^4)/8$, obtained by conditioning on their outer count and applying the independent flip probabilities in Proposition~\ref{prop:matching}. For example, their outer count distribution at $0,1,2,3,4$ under the mixture is $(1,2,6,2,1)/12$. By complement symmetry the one-cell forecast accuracy is
\[
 \frac12+\left(\frac16+\frac{\varepsilon}{48}\right)\frac{3+\lambda^4}{8}.
\]
For an independent future episode under the same regime, posterior regime probability $q_A$ gives risk $R_B+(R_A-R_B)q_A$. The best expected binary prediction accuracy therefore equals $1/2+(R_A-R_B)(A_{\rm test}-1/2)$, where $A_{\rm test}$ denotes optimal classification accuracy for the observed episode.

\paragraph{Likelihoods and terminal losses.}
For a specified observed string in block $i$ and $h,y\in\{0,1\}$ let $c_i(h,y)$ be the summed inner weight over completions with majority $y$, conditional on $U_i=h$. Use denominator $C_*=12$ for clean blocks and $C_*=320$ for $10\%$ replacement. A complete inner string of count $x$ has clean numerator $a(x)$ if $h=1$ and $a(5-x)$ otherwise. For replacement rate $.10$, replace its clean numerator $a_*$ by $24a_*+1$. The partial weights sum over missing positions with their binomial multiplicities.

Form the polynomial
\[
 \prod_{i=1}^5\sum_{h,y}c_i(h,y)z^h v^y=\sum_{u,s}d_{us}z^u v^s .
\]
The integer mass for regime $A$ and count $s$ is $\sum_u a(u)d_{us}$, with $a(5-u)$ for $B$. These are joint masses including the regime prior, with common denominator $Q=24C_*^5$. Sum over $s$ for regime totals and over regimes for event and complement totals. Classification and forecast costs take the smaller of their two totals. For rescue, subtract from the event mass the largest pivotal mass across choices. To compute the pivotal mass for $i$, retain only its terms with $y=1$ and take the coefficient for $s=3$ before summing over $u$ and regimes.

\paragraph{Optimization.}
For a hard budget $b$, initialize $V$ at depth $b$ with the chosen terminal cost. Let $s_{i,x}$ denote the sorted state after observing $x$ in block $i$. For earlier states $s$ use
\[
 V(s)=\min_{i:k_i<5}\big[V(s_{i,0})+V(s_{i,1})\big].
\]
The two child masses already include the probabilities of reaching them. Sorting preserves the continuation problem by exchangeability. The policy can keep the original names to implement its final choice. Induction over depth proves optimality. Divide the root value by $Q$. When minimizing loss $L_1$ first and $L_2$ among its minimizers, use $(Q+1)L_1+L_2$ in integer units. Every subtree's secondary mass is at most $Q$.

For a fixed labelled allocation, let $m_k$ count blocks of depth $k$ and $m_{kr}$ count blocks with state $(k,r)$. The number of transcripts represented by a sorted state is
\[
 \left[\prod_i\binom{k_i}{r_i}\right]\frac{\prod_k m_k!}{\prod_{k,r}m_{kr}!}.
\]
Sum terminal costs with these multiplicities and minimize across allocations. There are 252 sorted allocations over all budgets. The scripts check normalization for each allocation and compare the classification optima with a separate recursion on absolute likelihood differences.

\section{Boundary cases for verification}\label{app:limits}

A constant quota policy protects each unchanged topic. Under independent paths it also protects system risk by monotone coupling of the edited source. The converse in Proposition~\ref{prop:constant} uses strict response in at least one truth orientation of every unchanged topic. At $H=0$, a unanimous wrong source fails for every $k\le24$. Use $(15,15,15)$ everywhere except at $z=(0,0,0)$ where the rule uses $(16,14,15)$. On any edit entering or leaving this exception an unchanged topic has wrong share zero or one, so no unchanged risk rises at publication.

With known truth, $(15+\delta,15-\delta,15)$ for $\delta=\ind\{x_1>1/2\}$ protects all unchanged topics. Only a correction on topic 1 can change quotas, and it can only free checks for topic 2. With slack, the truth-blind rule $(14+\ind\{z_1>1/2\},15,15)$ also protects unchanged topics, since only the edited topic's quota can change.

For a lottery over feasible allocations, drawn before the reports, the exact condition for protection in expectation is that for each fixed $z_j$, both $\E[p_H(z_j,K_j)\mid z]$ and $\E[p_H(1-z_j,K_j)\mid z]$ be invariant to $z_{-j}$, where $K_j$ is the random quota. Apply the two directions of an edit as in Proposition~\ref{prop:constant}. These two expectations need not determine the quota distribution.

For example, randomly swap the first two entries of $(15+s,15-s,15)$ with equal probability. Let $u_s$ be the resulting mean risk at $x=1/2$ on either of the first two topics at $H=8$. The recursion below gives $u_0<u_1<u_2$. Use $s=1$ except when $z_1=z_2=1/2$. There mix $s=0$ with probability $(u_2-u_1)/(u_2-u_0)$ and $s=2$ otherwise. When a single edit crosses the exception, the unchanged member of this pair has $x=1/2$ and unchanged mean risk. Topic 3 always receives 15 checks. Requiring protection for each fixed random seed would restore the deterministic result seed by seed.

\section{A uniform numerical certificate}\label{app:bounds}

\paragraph{Exact probabilities.}
For $i,j\in\{26,\ldots,50\}$ set
\[
 v_j=\Prob(\Bin(50-k,x)=j),\qquad
 P_{ij}=\Prob(\Bin(50,M(i/50))=j).
\]
Then $p_H(x,k)=vP^H\mathbf1$, discarding lost mass without renormalizing. For $\E W_t$ in Table~\ref{tab:spill}, extend $v,P$ to all counts from 0 to 50 and sum $vP^t(0,1,\ldots,50)^\top$ over topics. This counts errors even after loss of the majority. For $x=a/b$ use integer numerators over $b^{50-k}(50^3)^{50t}$ after $t$ steps.

\paragraph{Quota bounds.}
Write $w(x)=x(1-x)$. Each raw quota increases in its own weight and decreases in each other weight. The maximum over both boxes is below 23. Before the edit each unchanged topic has raw quota at least
\[
 \frac{45w(.81)}{w(.81)+w(.79)+w(.97)}>19+2/3.
\]
A remainder above $2/3$ must receive an extra check with three topics. With one remaining check it is largest, and with two it cannot rank third since the remainders sum to two. The edited topic's raw quota is at most $45w(.97)/(w(.97)+2w(.81))<4$. Thus the others get at least 20 each and at least 41 together.

After the edit the edited topic has raw quota at least $45w(.39)/(w(.39)+2w(.79))>18+2/3$. The other two share at most 26 checks. Their raw quotas differ by at most
\[
 \frac{45(w(.79)-w(.81))}{w(.79)+w(.81)+w(.39)}<1.
\]
If their floors differ, the smaller has the larger remainder. Thus the rounded quotas differ by at most one and each is at most 13.

\paragraph{Enclosing the continuous box.}
For $H=0,\ldots,8$ set $L(x)=p_H(x,13)$ and $U_k(x)=p_H(x,k)$. For $H\ge9$ use $U_k(x)=p_9(x,k)$ and $L(x)=(vP^{25})_{50}$ at dose 13. The latter event entails survival at every horizon. All these functions are nondecreasing in $x$ by the common-uniform coupling of each draw, including the event of survival and absorption at 50. Take $v_i^*=.79+.02(i/20)^3$ for $0\le i\le20$. A lower bound for \eqref{eq:matched} on the entire box is
\begin{equation}\label{eq:certificate}
 \sum_{k\in\{20,21\}}\min_{0\le i<20}\big[L(v_i^*)-U_k(v_{i+1}^*)\big]-1.
\end{equation}
Using opposite endpoints on each interval covers all intermediate values. Table~\ref{tab:bounds} gives the certificate rounded down.

\begin{table}[ht]
\centering
\caption{Uniform lower bounds on the risk increase from \eqref{eq:certificate}. The last entry applies to every horizon from nine through infinity.}
\label{tab:bounds}
\small
\begin{tabular}{@{}lrrrrr@{}}
\toprule
$H$ & 0 & 1 & 2 & 3 & 4\\
Lower bound & .446900 & .453938 & .416362 & .395120 & .382184\\
\midrule
$H$ & 5 & 6 & 7 & 8 & $\ge9$\\
Lower bound & .375734 & .372525 & .370929 & .370134 & .369205\\
\bottomrule
\end{tabular}
\end{table}

\paragraph{An attainable gap.}
At $H=23$ take $(.97,.7913,.79)$ changing to $(.39,.7913,.79)$. The quotas change from $(4,20,21)$ to $(19,13,13)$. Write $(a,b,c)$ and $(d,e,f)$ for the respective survival probabilities. Direct rational evaluation gives $b+c\le a$ and $d\le e+f-1$. Before the edit place disjoint events of probabilities $b,c$ inside the event of probability $a$. Afterwards let the events of probabilities $e,f$ cover the space and place the event of probability $d$ inside their intersection. Given the indicators, sample each path from its local law conditioned on its survival indicator. This preserves all local path laws and gives
\[
 .371087382\le (e+f-1)-(b+c)<.371087383 .
\]
Thus the uniform lower bound and this upper bound on the infimum differ by less than $.19$ percentage points.

\paragraph{Changing the breadth threshold.}
Now let $(a,b,c)$ and $(d,e,f)$ be the survival probabilities at $H=8$ for rows one and three of Table~\ref{tab:spill}, respectively. Since $b+c<a<1$ and $0<d<e+f-1$, the same construction applies. The three tail probabilities increase simultaneously from $(a,b+c,0)$ to $(1,e+f-1,d)$.

\endgroup

\end{document}